\documentclass[letterpaper,11pt]{article}
\usepackage{graphicx}
\usepackage{gincltex}
\usepackage{tikz}
\usetikzlibrary{arrows.meta,patterns.meta}
\usepackage{amsfonts,amssymb,amsthm,amsmath}
\usepackage[margin=1in]{geometry}
\usepackage{mwcds-article}
\usepackage{orcidlink}
\newcommand{\OPT}{\operatorname{OPT}}
\newcommand{\OPTcov}{\operatorname{OPT}_{\mathrm{cov}}}
\newcommand{\tw}{\operatorname{tw}}
\newcommand{\bw}{\operatorname{bw}}
\newcommand{\dist}{\operatorname{dist}}
\newcommand{\interior}{\operatorname{Int}}
\newcommand{\Bell}{\operatorname{Bell}}
\newcommand{\wit}{\operatorname{wit}}
\newcommand{\poly}{\operatorname{poly}}
\newcommand{\ConstructTable}{\textsc{ConstructTable}}

\hypersetup{
  pdftitle={A Deterministic Polynomial-Time Approximation Scheme for Minimum-Weight Connected Dominating Set on Unit Disk Graphs},
  pdfauthor={Yuxi Liu, Kangyi Tian, Mingyu Xiao}
}
\title{A Deterministic Polynomial-Time Approximation Scheme for~\textsc{Minimum-Weight Connected Dominating Set} on~Unit~Disk~Graphs}
\newcommand{\authoremail}[1]{\small\href{mailto:#1}{\texttt{#1}}}
\author{%
  \begin{tabular}{@{}c@{\qquad}c@{\qquad}c@{}}
    Yuxi Liu\,\orcidlink{0009-0009-2171-9042} &
    Kangyi Tian\,\orcidlink{0009-0004-1756-8804} &
    Mingyu Xiao\,\orcidlink{0000-0002-1012-2373}\thanks{Corresponding author.}\\[0.3em]
    \multicolumn{3}{@{}c@{}}{\normalsize University of Electronic Science and Technology of China, Chengdu, China}\\
    \authoremail{yuxiliu823@gmail.com} &
    \authoremail{kangyitian947@gmail.com} &
    \authoremail{myxiao@uestc.edu.cn}
  \end{tabular}%
}
\date{}
\begin{document}
\maketitle
\begin{abstract}
We study \textsc{Minimum-Weight Connected Dominating Set} on
unit disk graphs. The goal is to find a minimum-cost vertex set that
induces a connected subgraph and contains a neighbor of every vertex
outside the set. We give a deterministic polynomial-time approximation
scheme, answering a question raised by \citet{Ambuhl2006}. For a feasible
instance with $n$ vertices, rational coordinates, and nonnegative rational
vertex costs, our algorithm finds a $(1+\varepsilon)$-approximate solution in
$n^{O(\varepsilon^{-9})}$ time for every rational $0<\varepsilon<1$.
\end{abstract}

\section{Introduction}\label{sec:problem}
In the \emph{unit disk graph} (UDG) model of a wireless network, nodes are points
in the plane and two nodes share a link if and only if their distance is at
most one~\citep{DBLP:journals/dm/ClarkCJ90}. In a wireless network, every node outside a \textit{routing backbone} must have a neighbor in it,
and any two backbone nodes must be joined by a path that uses only backbone
nodes~\citep{Cheng2003,DBLP:journals/monet/WanAF04}. These two requirements define a \emph{connected
dominating set} (CDS): a set of nodes is called a connected dominating set if it induces a connected graph and each node out of the set has a neighbor in the set. A connected dominating set is also called a \textit{backbone} of the graph.
In real-world applications, nodes may have different costs
and we need to find a backbone with a low cost~\citep{DBLP:journals/tpds/WangWL06}.
The \textsc{Minimum-Weight Connected Dominating Set} (\textsc{MWCDS})
problem asks for a CDS of minimum total cost~\citep{Ambuhl2006,DBLP:journals/tcs/ZouWXLDWW11}.

\begin{problemBox}{D-Input}{Minimum-Weight Connected Dominating Set}
\begin{tabularx}{\linewidth}{@{}>{\bfseries}l@{\quad}X@{}}
Input & A UDG $G=(V,E)$ with vertex costs $c:V\to\mathbb R_{\geq0}$.
For each vertex $v\in V$, we are given a point $p(v)$ specifying its position
in the plane.\\
Output & A minimum-cost CDS $S$ of $G$, or \emph{infeasible} if none exists.
\end{tabularx}
\end{problemBox}

\paragraph{Related work.}
A polynomial-time approximation scheme (PTAS) gives a $(1+\varepsilon)$-approximation solution
in polynomial time for each fixed $\varepsilon>0$.
In this paper, we mainly focus on PTAS's for different versions of dominating set problems.
For the unweighted version of \textsc{MWCDS} on UDGs,
\citet{Cheng2003} gave a PTAS for finding a CDS of minimum cardinality~\citep[see also][]{DBLP:journals/jgo/ZhangGWD09}. For \textsc{Minimum-Weight Dominating Set} (\textsc{MWDS}) on UDGs (no connectivity requirements),
\citet{LiJin2015} used their PTAS for \textsc{Weighted Unit Disk
Cover} (\textsc{WUDC}) to obtain a PTAS for this problem.
\citet{CohenAddad2016} obtained a PTAS for \textsc{MWCDS} on graphs of
bounded genus. UDGs can contain arbitrarily large cliques and hence can have
arbitrarily large genus.

As early as \citeyear{Ambuhl2006}, \citeauthor{Ambuhl2006} asked whether \textsc{MWCDS} on UDGs admits a PTAS.
They gave an $89$-approximation for this problem.
\citet{LiJin2015} obtained an
approximation ratio of $4.475+\varepsilon$, and \citet{Qin2021} subsequently obtained a ratio of
$3.32+\varepsilon$.
\citet{Zhou2025} still listed the existence of a PTAS
as an open question.

\paragraph{Our contributions.}
We give the first deterministic PTAS for \textsc{MWCDS} on UDGs
given by rational point coordinates and nonnegative rational vertex
costs. Let $n=|V|$. Write $c(S)$ for the total cost of a vertex set $S$
and $\OPT$ for the minimum cost of a CDS.
For every rational $0<\varepsilon<1$, our algorithm runs in
$n^{O(\varepsilon^{-9})}$ time. On feasible instances, it returns a CDS $S$ satisfying
\[
  c(S)\leq(1+\varepsilon)\OPT.
\]
\Cref{tab:approximation-results} compares our result with earlier work.

\begin{table}[htbp]
\centering\small
\caption{Approximation results for \textsc{WUDC} and domination problems on UDGs.
Our deterministic PTAS runs in $n^{O(\varepsilon^{-9})}$ time.}
\label{tab:approximation-results}
\begin{tabularx}{\linewidth}{@{}>{\raggedright\arraybackslash}Xll@{}}
\toprule
Problems & Results & References\\
\midrule
Unweighted CDS on UDGs & PTAS & \citet{Cheng2003}\\
\textsc{WUDC} & PTAS & \citet{LiJin2015}\\
\textsc{MWDS} on UDGs & PTAS & \citet{LiJin2015}\\
\midrule
\textsc{MWCDS} on UDGs & $89$-approximation & \citet{Ambuhl2006}\\
 & $(4.475+\varepsilon)$-approximation & \citet{LiJin2015}\\
 & $(3.32+\varepsilon)$-approximation & \citet{Qin2021}\\
 & PTAS & \textbf{This paper}\\
\bottomrule
\end{tabularx}
\end{table}

\begin{figure}[!htbp]
\centering
\includegraphics{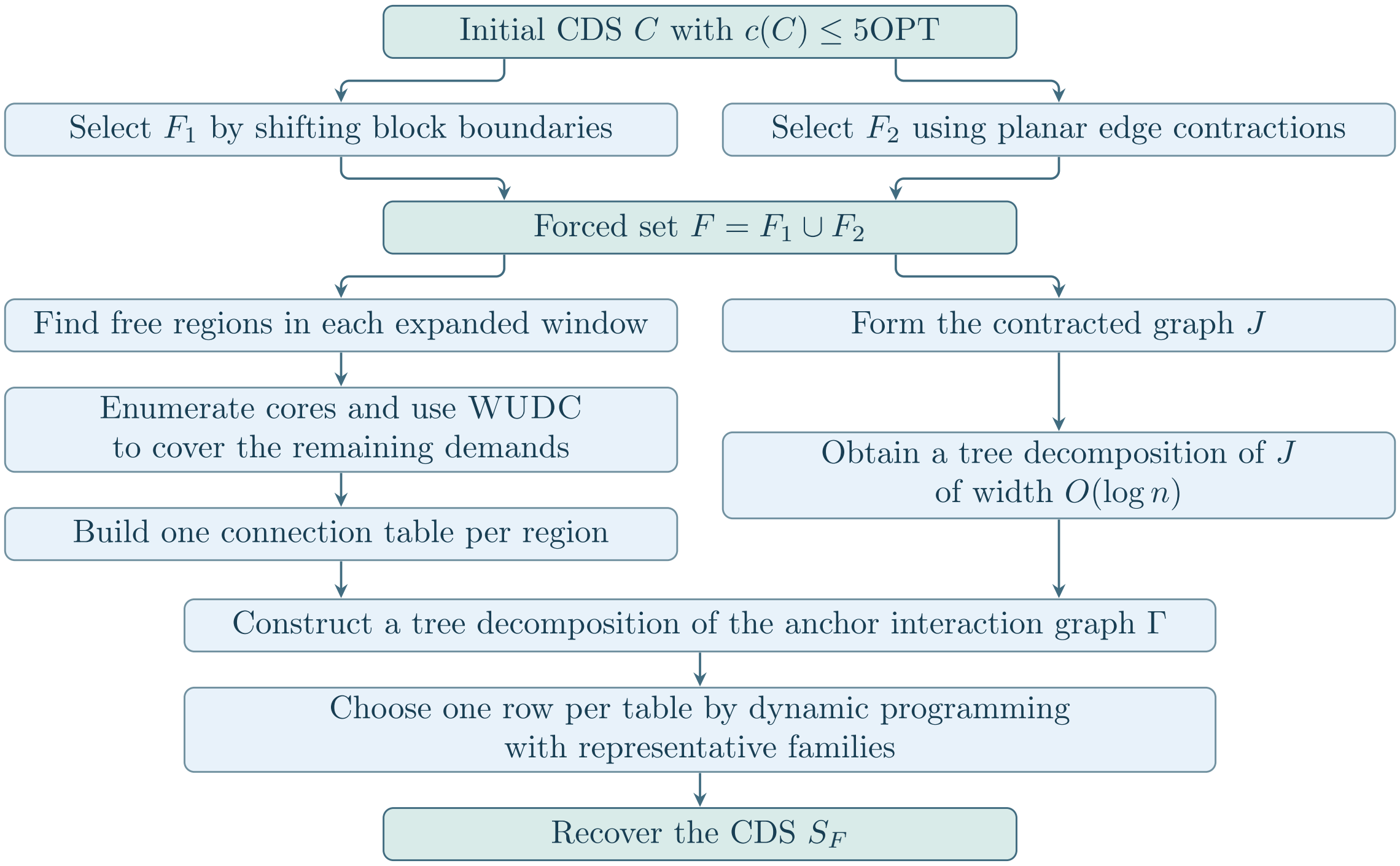}
\caption{One branch of the PTAS for fixed $\varepsilon$ and $F\ne\varnothing$.
Each row records a local solution. The anchors represent the components
of $G[F]$. Two anchors are adjacent in $\Gamma$ if they occur in a common table.}
\label{fig:algorithm-overview}
\end{figure}

\paragraph{Technical overview.}
We can assign each vertex to be dominated to one region, but
connecting several regions may require paying for a vertex more
than once. We first
use the algorithm of \citet{LiJin2015} to find a CDS $C$ of cost at most $5\OPT$.
We then use a branching procedure to explore different choices of a
\emph{forced set} $F\subseteq C$. In each branch, we seek a CDS
containing the chosen set $F$. We represent
the components of $G[F]$ by \emph{anchors}. It remains to connect
the anchors and dominate the vertices outside the closed neighborhood
$N[F]$. For any fixed optimal CDS $O$, the branch returns a CDS $S_F$
of cost
\[
 c(S_F)\leq (1+\eta)\OPT+c(F)+14c(O\cap N[F]),
\]
where $\eta$ is the accuracy parameter for local covering.
The last term accounts for repeated costs. We therefore bound how
often each vertex belongs to $F$ and to $N[F]$ across the branches.
\Cref{fig:algorithm-overview} illustrates one branch.

We partition the cells of a grid into
square blocks of equal size. By shifting the block boundaries~\citep{DBLP:journals/jacm/HochbaumM85}
and selecting nearby vertices of $C$ for $F_1$, we keep undominated
vertices away from the boundaries. To obtain $F_2$, we apply the
edge-contraction algorithm of \citet{CohenAddad2016} to an auxiliary
planar graph. Each selected edge contributes one or two vertices of $C$.
Doubling the weights of selected edges between rounds limits how often
each edge is selected. Only a constant number of edges can contribute
a vertex in the closed neighborhood of a given vertex. We create one
branch for each combination of a shift and a contraction round, with
$F=F_1\cup F_2$. Averaging over shifts and rounds gives a branch in which the two extra
costs sum to at most $(\varepsilon-\eta)\OPT$. We try all branches
without knowing $O$.

We expand each grid block and remove from its interior
all cells that contain a vertex of $F$ or intersect an edge between
two vertices of $F$. Consider one of the remaining connected
regions. We build its table by enumerating sets of vertices, called
\emph{cores}, with at most a constant number of vertices per cell.
For each feasible core we record which anchors of the region it connects.
To obtain a local solution, we use
the PTAS for \textsc{WUDC}~\citep{LiJin2015} to cover
the undominated vertices that lie in both the region and the
original block. Each added vertex shares a cell with a core vertex
and hence is adjacent to it.

For fixed $\varepsilon$, the contracted graph has treewidth $O(\log n)$.
A dynamic program on a tree decomposition derived from the contracted
graph chooses one local solution per region to connect
all anchors at minimum total local cost. In this decomposition, the anchors
of each table occur together in a bag, and the maximum bag size is
$b=O(\log n)$. The reduction of
\citet{Bodlaender2015} lets us keep only $2^{O(b)}$ weighted partitions
per bag while preserving this minimum.

\Cref{sec:preliminaries} introduces the grid and the auxiliary planar graph.
In \cref{sec:forcing}, we construct the forced sets and use an averaging
argument to bound the sum of the two extra costs in at least one branch.
In \cref{sec:tables}, we build the connection tables and bound the minimum
total cost of choosing one row from each table to connect all anchors.
In \cref{sec:global}, we use dynamic programming to find a choice attaining
this minimum and recover a CDS. We then prove the approximation guarantee
and analyze the running time. We conclude in \cref{sec:conclusion}.

\section{Preliminaries}\label{sec:preliminaries}
\subsection{Common Notation}

\paragraph*{Graph notation.}
Let $\mathcal I=(V,p,c)$ denote the input instance of \textsc{MWCDS}.
Two vertices $u,v\in V$ are adjacent in $G$ if and only if
$\|p(u)-p(v)\|_2\leq1$. If $uv\in E(G)$, we call $u$ a \emph{neighbor} of $v$.
For a vertex $v$, its \emph{open neighborhood} $N(v)$ is the set of its
neighbors in $G$, and its \emph{closed neighborhood} is $N[v]=N(v)\cup\{v\}$.
For a vertex set $X\subseteq V$, let $N(X)=\bigl(\bigcup_{v\in X}N(v)\bigr)\setminus X$
and $N[X]=N(X)\cup X$.

For a vertex $v$ of a graph $G$, the \emph{connected component} of $G$
containing $v$ is the subgraph induced by all vertices reachable from $v$
by a path in $G$.
For a graph $G$, we say that two vertex sets $X_1,X_2\subseteq V(G)$
are \emph{connected in $G$} if $G$ contains a path from some $v_1\in X_1$
to some $v_2\in X_2$.

For a graph $G$ and an edge set $S\subseteq E(G)$, let $G/S$ denote the
graph obtained by contracting all edges in $S$. For a subgraph $K$ of $G$,
we write $G/K$ for $G/E(K)$.

\paragraph*{Partitions.}
A \emph{partition} $\pi$ of a set $Y$ is a collection of pairwise disjoint
nonempty subsets whose union is $Y$. These subsets are the \emph{blocks} of
$\pi$, and $|\pi|$ denotes the number of blocks in $\pi$. A \emph{weighted partition} of $Y$ is
a pair $(\pi,w)$, where $\pi$ is a partition of $Y$ and $w$ is a nonnegative integer.
To form the \emph{join} $\pi\sqcup\sigma$ of two partitions of $Y$, start with
the blocks of both partitions and repeatedly merge intersecting blocks until
the remaining blocks are pairwise disjoint.

\paragraph*{Geometric notation.}
In geometric expressions, we also write $v$ for its position $p(v)$.
All segments are closed, so $[u,v]$ contains both $u$ and $v$.
For two points $u$ and $v$, we write $\dist(u,v)$ for their \emph{Euclidean distance}
$\|u-v\|_2$. Let $A$ be a line, a segment, or the boundary of a rectangle.
For a point $p$, $\dist(p,A)$ is the minimum of $\|p-x\|_2$ over all $x\in A$.
For two segments $s$ and $t$, $\dist(s,t)$ is the minimum of $\|x-y\|_2$ over
all $x\in s$ and $y\in t$.

We write $\partial A$ for the \emph{boundary} of a planar set $A$.
The boundary of a rectangle is the union of its four sides. The boundary of
a rectangular partition is the union of the boundaries of its rectangles.
The \emph{interior} of $A$ is $\interior(A)=A\setminus\partial A$.

\paragraph*{Cells, blocks, and windows.}
In the square grid, a \emph{cell} $g$ with lower-left corner $(a,b)$ is the half-open square
$[a,a+1/4)\times[b,b+1/4)$. Each point belongs to exactly one such cell.
For a vertex $v$, let $g(v)$ denote this cell. Henceforth, by
a slight abuse of notation, we identify each cell $g$ with its closure.
Two cells are \emph{adjacent} if and only if they share a side.

For a positive integer $k$, a \emph{block} $B$ is a half-open square spanning
$k$ consecutive rows and $k$ consecutive columns of cells. In a fixed block
partition, the row and column of $g(v)$ determine the block $B(v)$ to which
$v$ belongs. The \emph{expanded window} $B^+$ is the closed square obtained
by extending $B$ by $20$ cells on each side.

\subsection{Input Preparation}
If $G$ is disconnected, we report that no CDS exists and stop.

\begin{lemma}[General position]\label{L-Ch2}
Given an \textup{\textsc{MWCDS}} instance on $n$ points, we can construct an equivalent instance
in general position and choose the grid origin in $n^{O(1)}$ time.
The perturbed points and the grid satisfy the following conditions.
\begin{enumerate}
\item The points are pairwise distinct and no three are collinear.
\item No two points are at distance exactly $1$.
\item No point lies on a grid line.
\end{enumerate}
The transformation preserves the graph $G=(V,E)$ and all vertex costs.
Thus a vertex set is a CDS in one instance if and only if it is a CDS in
the other, and its cost is the same in both.
\end{lemma}
\begin{proof}
It suffices to preserve which pairs of points are at distance at most
one. Let $\Delta$ be the minimum of $1$ and all positive values of
$\dist(u,v)^2-1$ over pairs of input points. Set
$\theta=\Delta/(8(1+\Delta))$ and multiply all coordinates by $1-\theta$.
An edge now has length at most $1-\theta$. For a nonedge the squared
distance is at least
\[
 (1-\theta)^2(1+\Delta)\geq 1+3\Delta/4>(1+\theta)^2.
\]
We may therefore perturb each point within an open disk of radius $\theta/4$
centered at its scaled position without changing adjacency or creating a pair at distance one.

Choose the new positions one at a time. For each coordinate try $n^2+1$
equally spaced rational offsets in $(-\theta/8,\theta/8)$. Choose an
$x$-coordinate distinct from all earlier ones. Each line through two
earlier points rules out at most one $y$-coordinate on this vertical
line. There are at most $\binom{n}{2}$ such lines, so an available
$y$-coordinate exists. The displacement is less than $\theta/4$.

For each coordinate of the grid origin, try $n+1$ equally spaced
values in $[0,1/4)$. Each point rules out at most one value modulo
$1/4$ on each axis. This gives a grid with no point on a grid line.
All tests take polynomial time. The graph and the vertex costs are
unchanged, so the same vertex sets are CDSs with the same costs.
\end{proof}

We use these coordinates and this grid throughout. The points in each cell
form a clique, and every neighbor of a point in a cell $g$ lies in the
$9\times9$ array of $81$ cells centered at $g$.

\subsection{The Auxiliary Grid Graph and Cell Sets}

\begin{lemma}[Geometric separation of components]\label{L-Separation}
Let $uv$ be an edge of $G$. Let $x$ be a vertex not in $N[u]\cup N[v]$.
Then the distance from $x$ to the segment $[u,v]$ is greater than $\sqrt3/2$.
If a vertex $y$ outside $N[u]\cup N[v]$ is adjacent to $x$, then the distance
between the segments $[x,y]$ and $[u,v]$ is also greater than $\sqrt3/2$.
\end{lemma}
\begin{proof}
Both $\|x-u\|_2$ and $\|x-v\|_2$ exceed one. If a closest point of
$[u,v]$ to $x$ is an endpoint, the first bound follows immediately.
Otherwise the perpendicular foot is at distance at most $\|u-v\|_2/2\le1/2$
from the nearer endpoint. By the Pythagorean theorem, the squared distance
from $x$ to the segment is greater than $1-1/4=3/4$.

If the two segments intersected, at an intersection point we could choose
an endpoint of each segment within distance $1/2$. These two endpoints
would be adjacent. Thus the segments are disjoint. Their minimum distance
is attained by an endpoint and a point of the other segment. Indeed, an
interior minimizing pair would give a common perpendicular, so the segments
would be parallel and the pair could be slid until one point reached an
endpoint. Apply the first bound at that endpoint, interchanging the two
segments when necessary.
\end{proof}

\begin{figure}[htbp]
\centering
\includegraphics{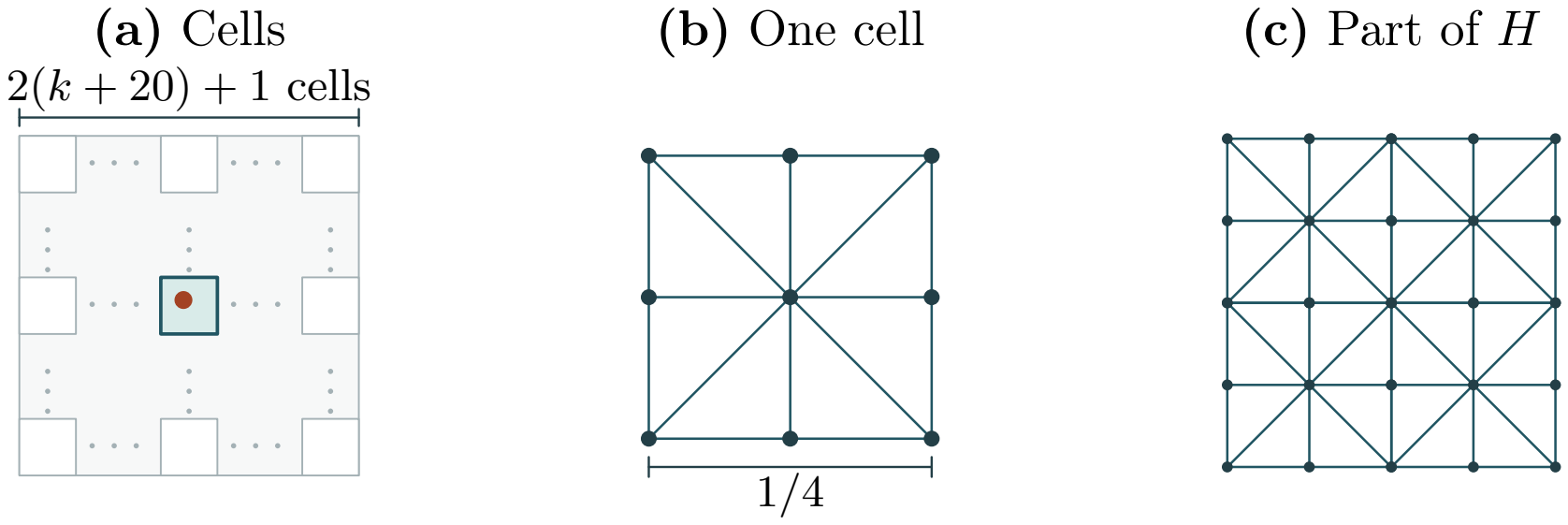}
\caption{The construction of $H$. In (a), the dot marks $v$ and the
shaded cell is $g(v)$. Ellipses indicate omitted rows and columns. Each
cell contributes the nine vertices and sixteen edges in (b).
In (c), four neighboring cells share the vertices and edges on their common sides.}
\label{fig:definition2-grid}
\end{figure}

\begin{definition}[The auxiliary planar graph]\label{D-Grid}
To cover the expanded windows, we construct an \emph{auxiliary planar graph}
$H$ as a union of graphs drawn in individual cells. For each vertex $v$
of $G$, include all cells whose row and column indices differ from those
of $g(v)$ by at most $k+20$.
In each cell, take its four corners, four side midpoints, and
center as vertices. Join the center to the corners and midpoints, and join
each midpoint to the two corners of its side. Adjacent cells share their
boundary vertices and edges. We use the planar embedding of $H$ given by
the grid (see \cref{fig:definition2-grid}). The maximum degree of $H$
is at most eight, and $|V(H)|+|E(H)|=O(k^2n)$.
\end{definition}

\begin{figure}[htbp]
\centering
\includegraphics{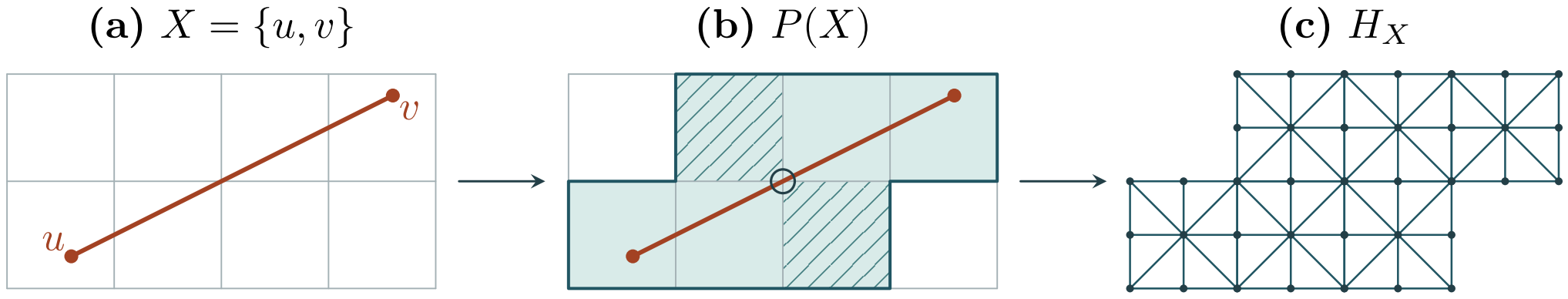}
\caption{From $X$ to $P(X)$ and $H_X$. In (a), $X=\{u,v\}$ and $uv$ is an
edge of $G$. The segment $[u,v]$ crosses the interiors of four cells.
In (b), the circled corner is the only point of the segment in either hatched cell.
The union of the six shaded cells is $P(X)$. The grid subgraphs in
these same six cells form $H_X$ in (c).}
\label{fig:definition3-cell-set}
\end{figure}

\begin{definition}[Cell sets and their grid subgraphs]\label{D-CellSet}
For $X\subseteq V$, the \emph{cell set} of $X$ is the set of all cells $g$
that contain a vertex of $X$ or intersect the segment $[u,v]$ for some edge
$uv$ of $G[X]$. Contact at a side or a single corner suffices.
Let $P(X)$ be the union of these cells, with all holes retained.
The corresponding \emph{grid subgraph} $H_X\subseteq H$ is the union of
the subgraphs that these cells contribute to $H$ (see \cref{fig:definition3-cell-set}).
\end{definition}

\begin{lemma}[Component correspondence]\label{L-CellSetComponents}
Let $X_1,\ldots,X_m$ be the vertex sets of the connected components of
$G[X]$. The connected components of $P(X)$ are exactly
$P(X_1),\ldots,P(X_m)$, and those of $H_X$ are exactly
$H_{X_1},\ldots,H_{X_m}$.
\end{lemma}
\begin{proof}
Draw each component using its vertices and the straight segments of its
edges. Its drawing is connected. Every cell selected for that component
intersects the drawing, so their union is connected. A chain of touching
cells gives a connected union of their grid subgraphs as well. Two cells
touching only at a corner still share that grid vertex.

Suppose cells selected for two different components intersect. Choose a
point of each drawing in its respective cell. Their distance is
at most twice the diameter of a cell, namely $\sqrt{2}/2$. Vertices from
different components are more than one unit apart. For a vertex and a
segment, or for two segments, \cref{L-Separation} gives distance greater
than $\sqrt{3}/2$. Both lower bounds exceed $\sqrt{2}/2$, a contradiction.
Thus the finitely many closed unions are pairwise disjoint, and their grid
subgraphs share no vertex.
\end{proof}

\begin{corollary}[Cells and edge segments disjoint from $P(X)$]\label{C-ResidualSeparation}
For $X\subseteq V$ and $W=V\setminus N[X]$,
\[
v\in W\implies g(v)\cap P(X)=\varnothing,
\qquad
uv\in E(G[W])\implies[u,v]\cap P(X)=\varnothing.
\]
In particular, $V\cap P(X)\subseteq N[X]$.
\end{corollary}
\begin{proof}
There is no edge between $X$ and $W$. The components of $G[X\cup W]$
therefore lie wholly in one of the two sets. By \cref{L-CellSetComponents},
$P(X)$ and $P(W)$ are disjoint. The cell of each vertex of $W$ and the
segment of each edge of $G[W]$ lie in $P(W)$. In particular no vertex
outside $N[X]$ lies in $P(X)$.
\end{proof}

\subsection{Some Known Results}
We introduce some known properties and results used in our algorithm.
We first recall how to find an initial CDS by using known approximation algorithms. We then introduce branchwidth
reduction by contraction (BR) and representative families of weighted
partitions (RP, see also \citealp{Fomin2016}).

\subsubsection{\textsc{MWCDS} and \textsc{Restricted Unit Disk Cover}}
\begin{lemma}[\citet{LiJin2015}, a constant-factor approximation for \textsc{MWCDS}]\label{E-CDS}
For every fixed $\xi>0$, a CDS $C$ with
$c(C)\leq(4.475+\xi)\OPT$ can be computed in polynomial time.
For $\xi=1/2$, we have $c(C)\leq4.975\OPT\leq5\OPT$,
and the running time is $T_{\mathrm{CDS}}(n)=n^{O(1)}$.
\end{lemma}

\begin{problemBox}{D-Cover}{Restricted Unit Disk Cover}
\begin{tabularx}{\linewidth}{@{}>{\bfseries}l@{\quad}X@{}}
Input & A set $P$ of \emph{demand points} in the plane, a set $Q$ of \emph{candidate centers},\newline
and a cost function $c:Q\to\mathbb R_{\geq0}$.\\
Output & A minimum-cost set of centers $D\subseteq Q$ whose closed unit disks cover $P$.
\end{tabularx}
\end{problemBox}
The sets $P$ and $Q$ may overlap.
Let $\OPTcov(P,Q)$ denote the minimum of $c(D)=\sum_{q\in D}c(q)$
over all covers $D$. It is $0$ if $P=\varnothing$ and $+\infty$ if no cover exists.

When $P,Q\subseteq V$, $D$ covers $P$ exactly when $P\subseteq N[D]$.
For $P=Q=V$, this is \textsc{MWDS} on $G$.

\begin{lemma}[{\citet[Thm.~1]{LiJin2015}, approximation scheme for \hyperlink{D-Cover}{\textsc{Restricted Unit Disk Cover}}}]\label{E-WC}
For a feasible instance and $0<\eta<1$, a deterministic algorithm returns
$D\subseteq Q$ covering every demand and satisfying
\[
c(D)\leq(1+\eta)\OPTcov(P,Q).
\]
For $N=|P|+|Q|\geq2$, the algorithm runs in $N^{O(\eta^{-9})}$ time.
\end{lemma}

\subsubsection{Tree Decompositions and Weighted Partitions}
\begin{definition}[Tree decomposition and treewidth]\label{D-TreeDecomposition}
For a graph $G$, a \emph{tree decomposition} is a pair
$(T,\{B_t\}_{t\in V(T)})$, where $T$ is a tree and the \emph{bag} $B_t$
at each node $t$ is a subset of $V(G)$.
The bags cover $V(G)$, and for every edge $e$ of $G$ some bag contains both
endpoints of $e$. For every vertex $v$, the nodes $t$ with $v\in B_t$ induce a
connected subtree of $T$. The \emph{width} of the decomposition is
$\max_{t\in V(T)}|B_t|-1$. The \emph{treewidth} $\tw(G)$ is the minimum width of a
tree decomposition of $G$.
\end{definition}

{We use the planar case of the branchwidth reduction theorem with
weights on edges only. The original algorithm returns a branch
decomposition. Since our dynamic program uses the bags of a tree
decomposition, we convert the returned decomposition in polynomial
time, preserving the asymptotic width bound (see \cref{E-Planar}).}

{The original theorem gives a polynomial running time for fixed
genus, branchwidth parameter $b_{\mathrm{BR}}$, and contraction
fraction $\delta$. Here the genus is zero, but $b_{\mathrm{BR}}$
and $\delta$ depend on $\varepsilon$, so we need a polynomial
bound whose exponent is independent of both parameters. The planar
recursion has logarithmic depth and uses the separator
algorithm~\citep[Thm.~2.1]{CohenAddad2016} only when the separator
parameter is at most the number of vertices. Otherwise, a single bag
suffices.}

\begin{lemma}[{Low-cost contraction in a planar graph, \citet[Thm.~1.4]{CohenAddad2016}}]\label{E-BR}
Given a connected simple planar graph $H$, a nonempty connected subgraph $B\subseteq H$,
an integer $b_{\mathrm{BR}}\geq3$ with
$\bw(H/B)\leq b_{\mathrm{BR}}-1$, nonnegative integer artificial edge
weights $a$, and rational $0<\delta<1$, one can find $K\subseteq B$ with
\[
a(E(K))\leq\delta a(E(B)),\qquad
\tw(H/K)=O\bigl(b_{\mathrm{BR}}\delta^{-1}\log(|V(H)|+1)\bigr).
\]
The algorithm returns $K$ together with a tree decomposition of $H/K$ of
the stated width. The algorithm runs in $|V(H)|^{O(1)}$ time.
\end{lemma}

\begin{lemma}[{\citet[Lem.~3.6 and Thm.~3.7]{Bodlaender2015}, representative weighted partitions}]\label{E-RP}
Let $Y$ be a finite set and let $\mathcal A$ be a finite family of weighted
partitions of $Y$. For each partition $\sigma$ of $Y$, define
\[
\operatorname{opt}(\sigma,\mathcal A)
=\min\{w:(\pi,w)\in\mathcal A,\ |\pi\sqcup\sigma|\leq 1\},
\]
with $\min\varnothing=+\infty$.
A \textit{representative subfamily} of $\mathcal A$ is a subfamily
$\mathcal A'\subseteq\mathcal A$ that preserves this value for every $\sigma$.
A deterministic algorithm returns such a subfamily with $|\mathcal A'|\leq2^{|Y|}$.
Its running time is
$|\mathcal A|2^{O(|Y|)}\poly(|Y|)$. Union, insert, shift, glue, legal
projection, and join preserve representation.
\end{lemma}

\begin{lemma}[\citet{Eppstein2000} and \citet{CohenAddad2016}, width of planar graphs]\label{E-Planar}
A planar graph $J$ of radius $d$ has treewidth $O(d)$ and satisfies
$\tw(J)=\Theta(\bw(J))$.
Edge contraction does not increase treewidth.
\end{lemma}
We apply these facts to the auxiliary planar graph.

\begin{definition}[Nice tree decomposition]\label{D-NiceDecomposition}
A \emph{nice tree decomposition} is a rooted tree decomposition with an empty
root bag in which each node $t$ has one of the following four types~\citep{Kloks1994}.
\begin{itemize}
\item \emph{Leaf.} The node $t$ has no children and $B_t=\varnothing$.
\item \emph{Introduce vertex.} The node $t$ has one child $t'$ and
$B_t=B_{t'}\cup\{v\}$ for some $v\notin B_{t'}$.
\item \emph{Forget vertex.} The node $t$ has one child $t'$ and
$B_t=B_{t'}\setminus\{v\}$ for some $v\in B_{t'}$.
\item \emph{Join.} The node $t$ has two children $t_1,t_2$ and
$B_t=B_{t_1}=B_{t_2}$.
\end{itemize}
\end{definition}

\begin{lemma}[{\citet[Lem.~7.4]{Cygan2015}, construction of a nice tree decomposition}]\label{E-TDUpdate}
If a graph $G$ admits a tree decomposition of width at most $\mathrm{tw}$, then it
also admits a nice tree decomposition of width at most $\mathrm{tw}$. Moreover,
given a tree decomposition $(T,\{B_t\}_{t\in V(T)})$ of $G$ of
width at most $\mathrm{tw}$, one can in time $O\bigl(\mathrm{tw}^2\cdot\max(|V(T)|,|V(G)|)\bigr)$
compute a nice tree decomposition of $G$ of width at most $\mathrm{tw}$ that has
at most $O(\mathrm{tw}|V(G)|)$ nodes.
\end{lemma}

\section{Constructing the Forced Sets}\label{sec:forcing}
Our algorithm begins with a CDS $C$, which we compute
by applying \cref{E-CDS} with $\xi=1/2$ to the instance prepared by
\cref{L-Ch2}.
Thus $c(C)\leq5\OPT$. In each branch we form a \emph{forced set}
$F=F_1\cup F_2\subseteq C$ and require the solution to contain $F$.
The first set $F_1$ consists of the vertices of $C$ near the shifted
block boundaries. Every vertex outside $N[F_1]$ then lies at distance
at least $4$ from the boundary of its block. We choose $F_2$ so that
the contracted graph $H/H_F$ has bounded treewidth. The cost bound in
\cref{T-Force} follows by averaging over all branches.

Before constructing the forced sets, choose the power of two $e$ satisfying
$\varepsilon/2<e\leq\varepsilon$ and set
\begin{equation}\label{eq:accuracy-parameters}
\eta=e/4,\qquad k=\lceil70720/e\rceil,\qquad \delta=e/25894080.
\end{equation}

\subsection{Block Shifting for \texorpdfstring{$F_1$}{F1}}
First partition the grid into blocks with lower-left corners at
$(ak/4,bk/4)$ for $a,b\in\mathbb Z$. Denote this partition by
$\mathcal B_{(0,0)}$. For $s=(s_x,s_y)\in\{0,\ldots,k-1\}^2$, let
$\mathcal B_s$ be the partition obtained by shifting the block boundaries
$s_x$ columns to the right and $s_y$ rows up.

\begin{figure}[htbp]
\centering
\includegraphics{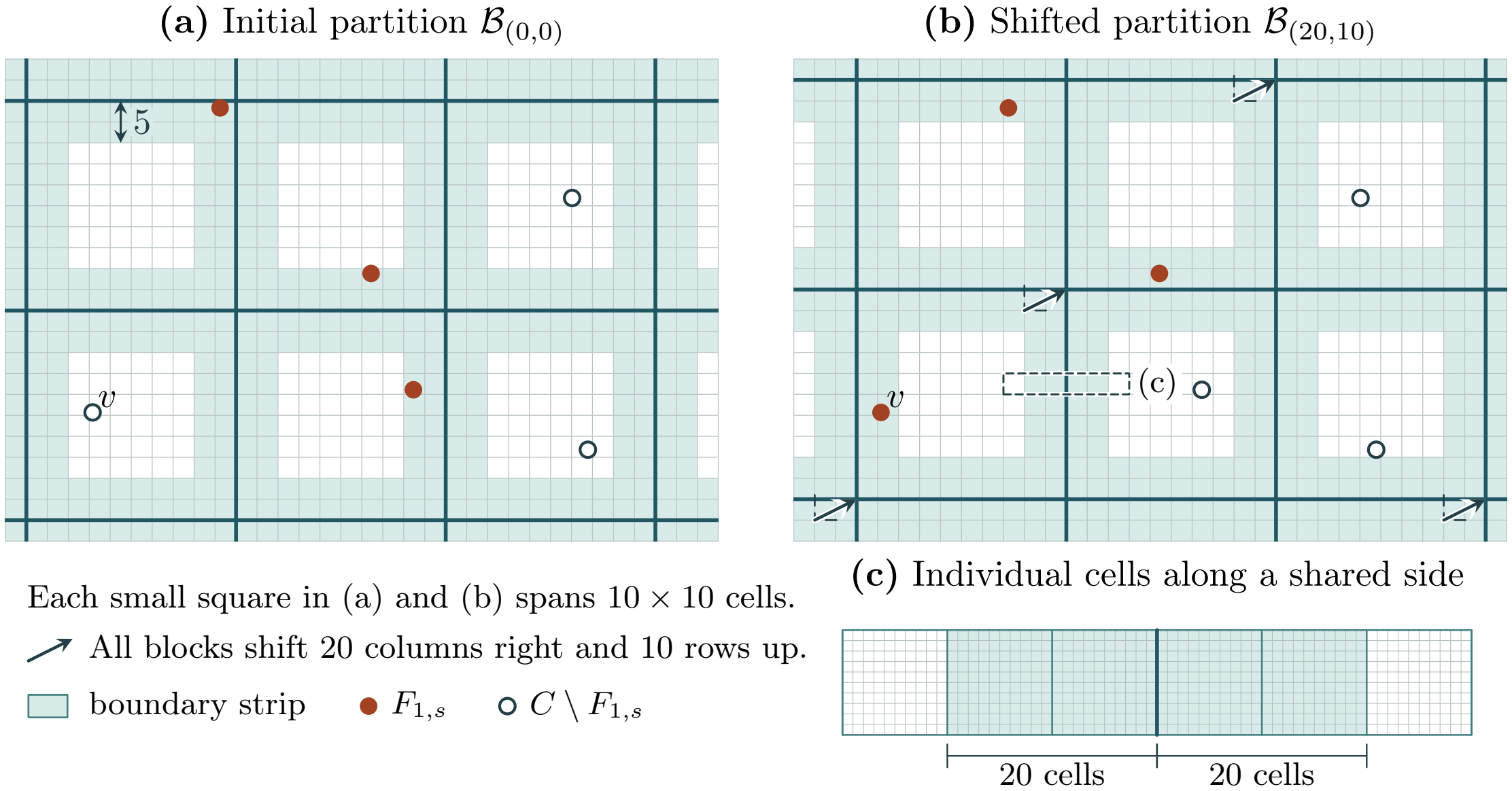}
\caption{Block shifting with $k=100$. Each small square in (a) and (b)
represents $10\times10$ cells. All blocks shift $20$ columns right and $10$
rows up while the input points stay fixed, bringing $v$ into $F_{1,s}$.
Panel (c) shows individual cells across the right side of $B(v)$. The
shaded strip extends $20$ cells into each block, the width of two small
squares in (b).}
\label{fig:block-shifting}
\end{figure}

For each block, its \emph{boundary strip} is the set of cells in its first
or last $20$ rows or its first or last $20$ columns. In $\mathcal B_s$,
we select each $v\in C$ whose cell $g(v)$ belongs to the boundary strip
of $B(v)$ (see \cref{fig:block-shifting}). The strip is $20/4=5$ units wide.
Since no input vertex lies on a grid line, the selected set is
\[
F_{1,s}=\{v\in C:\dist(v,\partial B(v))<5\}.
\]
If $v$ is less than $4$ units from a side of its block, choose a vertex
$u\in C\cap N[v]$. Since $\dist(u,v)\leq 1$, $u$ is less than $5$ units
from the line through that side and hence belongs to $F_{1,s}$.

\begin{definition}[Block isolation]\label{D-BlockIsolation}
Let $F\subseteq V$ and let $\mathcal B$ be a block partition. We say that
$(F,\mathcal B)$ satisfies \emph{block isolation} if
$\dist(v,\partial B(v))\geq4$ for every $v\in V\setminus N[F]$.
\end{definition}

\begin{lemma}[Boundary shifting]\label{L-Shift}
For each shift $s$ and each $F$ with $F_{1,s}\subseteq F\subseteq V$,
the pair $(F,\mathcal B_s)$ satisfies block isolation. Over all $k^2$
shifts we have
\begin{align*}
|\{s:v\in F_{1,s}\}|&\leq80k &&(v\in C),\\
|\{s:v\in N[F_{1,s}]\}|&\leq96k &&(v\in V).
\end{align*}
\end{lemma}
\begin{proof}
As observed above, every vertex at distance less than four from a
block side belongs to $N[F_{1,s}]$. Since $F_{1,s}\subseteq F$,
this proves block isolation.

For a fixed cell, exactly $40$ choices of $s_x$ place it in the first
or last $20$ columns of its block. Each allows all $k$ choices of $s_y$.
The same count applies to rows, giving at most $40k+40k=80k$ shifts.

If $v\in N[F_{1,s}]$, its cell is within four rows and four columns
of the cell of some selected vertex, since their distance is at most
one and neither lies on a grid line. Thus $g(v)$ lies in the first or
last $20+4=24$ columns of its block or in the first or last $24$ rows.
There are $48$ choices of $s_x$ in the first case and $48$ choices of
$s_y$ in the second, giving at most $48k+48k=96k$ shifts in total.
\end{proof}

\begin{lemma}[Locality under block isolation]\label{L-BlockLocality}
If $(F,\mathcal B)$ satisfies block isolation and $v\in V\setminus N[F]$,
then $B(v)$ contains all vertices and edge segments of every path in $G$
that starts at $v$ and has at most two edges.
\end{lemma}
\begin{proof}
Each edge has length at most one, so the entire path lies in the closed
disk of radius two centered at $v$. By block isolation,
$\dist(v,\partial B(v))\geq4$, so this disk lies in the interior of $B(v)$.
\end{proof}

\subsection{Constructing \texorpdfstring{$F_2$}{F2}}
For each contraction round $i$, we construct a set $F_{2,i}$ from the
approximate solution $C$. Let $H$ be the auxiliary graph of
\cref{D-Grid}. Applying \cref{D-CellSet} to $C$ gives $P(C)$ and the
grid subgraph $H_C$, which we use as the \emph{backbone}. Our
goal is to choose $F_{2,i}\subseteq C$ so that $H/H_{F_{2,i}}$ has
small treewidth for every $i$.

We use \cref{E-BR} to select edges of $H_C$ for contraction.
The width bound in \cref{E-BR} depends on the branchwidth of $H/H_C$.
By \cref{E-Planar}, it suffices to bound the radius of this graph.

\begin{lemma}[Backbone connectivity and contraction radius]\label{L-Skeleton}
The graph $H_C$ is connected. The radius of $H/H_C$ is $O(k)$.
\end{lemma}
\begin{proof}
Since $G[C]$ is connected, $H_C$ is connected by \cref{L-CellSetComponents}.
Fix any vertex $z$ of $H$. By \cref{D-Grid}, we can choose a cell $g$
containing $z$ and an input vertex $q$ such that the row and column
indices of $g$ differ from those of $g(q)$ by at most $k+20$.
Choose a vertex $u\in C\cap N[q]$. Since $\dist(u,q)\leq 1$,
$g(u)$ is within four rows and four columns of $g(q)$. Thus $g$ and
$g(u)$ are at most $k+24$ cells apart in each coordinate direction.

It takes at most one edge to reach the center of $g$ from $z$.
We then walk to the center of $g(u)$, first horizontally and then
vertically. Every cell along the way is within $k+20$ rows and columns
of $g(q)$, so the path lies in $H$. We change cells at most $2(k+24)$
times, using two edges each time via the midpoint of the shared side.
Since the center of $g(u)$ belongs to $H_C$, every vertex of $H/H_C$
is at distance at most $1+4(k+24)=O(k)$ from the vertex obtained by
contracting $H_C$.
\end{proof}

By \cref{E-Planar,L-Skeleton}, $\bw(H/H_C)=O(k)$. We may therefore take $b_{\mathrm{BR}}=O(k)$ in
\cref{E-BR}.

To control how often an edge is selected, the algorithm runs for $t$
rounds on the same graphs $H$ and $H_C$, updating the edge weights
between calls to \cref{E-BR}. Initially, we give weight one to the
edges of $H_C$ and zero to the other edges of $H$. In round $i$, we
apply \cref{E-BR} with the current weights to obtain a subgraph
$K^{(i)}\subseteq H_C$ and a tree decomposition of $H/K^{(i)}$ of small
width. We then double the weights of the edges of $K^{(i)}$ for the next
call.

Let $F_{2,i}$ consist of the vertices of $C$ chosen as witnesses for
the edges of $K^{(i)}$. Since $K^{(i)}\subseteq H_{F_{2,i}}$, the treewidth
bound for $H/K^{(i)}$ also holds for $H/H_{F_{2,i}}$.

\subsubsection{Selecting the Edges to Contract}
\Cref{alg:br-rounds} shows how we select the edges of $H_C$ to contract in each round.

\begin{algorithm}[htbp]
\caption{BR rounds}\label{alg:br-rounds}
\begin{algorithmic}[1]
\Require The approximate solution $C$, graphs $H$ and $H_C$, and $0<\delta\leq 1/4$.
\Ensure Edge witnesses in $C$ and, for each $i$, $K^{(i)}$ and a tree decomposition of $H/K^{(i)}$.
\State Set $m=|E(H_C)|$ and $t=\bigl\lceil\max\{1,\lceil\log_2(m+1)\rceil\}/\delta\bigr\rceil$.\label{line:br-count}
\State Fix witnesses in $C$ for each edge of $H_C$.\label{line:br-witness}
\State Give weight one to each edge of $H_C$ and zero to every other edge of $H$.\label{line:br-init}
\For{$i=1,\ldots,t$}\label{line:br-loop}
  \State Apply \cref{E-BR} with the current weights. Remove isolated vertices from $K^{(i)}$ and save $K^{(i)}$ and the tree decomposition of $H/K^{(i)}$.\label{line:br-select}
  \State Double the weight of every edge in $E(K^{(i)})$.\label{line:br-double}
\EndFor
\end{algorithmic}
\end{algorithm}

Line~\ref{line:br-count} sets the number of rounds $t$ from $m=|E(H_C)|$ and $\delta$.
In line~\ref{line:br-witness}, we fix one or two vertices of $C$ as witnesses for
each edge of $H_C$. We give the selection rule in the next subsection (\cref{D-Witness}).
Line~\ref{line:br-init} assigns initial weight one to the edges of $H_C$ and zero
to the other edges of $H$.

Line~\ref{line:br-loop} repeats the next two steps for $i=1,\ldots,t$.
In line~\ref{line:br-select}, we apply \cref{E-BR} with the current edge weights,
remove isolated vertices from the returned subgraph $K^{(i)}$, and save $K^{(i)}$ and
the tree decomposition of $H/K^{(i)}$.
Line~\ref{line:br-double} doubles the weight of each selected edge.

\begin{lemma}[Edge selection and decomposition width]\label{L-BRFamily}
\Cref{alg:br-rounds} has the following properties.
\begin{enumerate}[label=\textup{(\roman*)},ref=\thelemma(\roman*),leftmargin=*,nosep]
\item\label[lemma]{L-Doubling} For each edge $e$ of $H_C$, fewer than $3\delta t$ rounds $i$ satisfy $e\in E(K^{(i)})$.
\item\label[lemma]{it:br-width} In round $i$, the algorithm returns a subgraph $K^{(i)}\subseteq H_C$
  and a tree decomposition of $H/K^{(i)}$ of width $O(k\delta^{-1}\log(kn))$.
\end{enumerate}
\end{lemma}
\begin{proof}
Initially the edges of $H_C$ have total weight $m$. By \cref{E-BR},
doubling the weights of the selected edges multiplies this total by at
most $1+\delta$ in each round. If an edge is selected in $j$ rounds,
its final weight is $2^j$ and cannot exceed the total weight. Thus
\[
  2^j\leq m(1+\delta)^t.
\]
The choice of $t$ in line~\ref{line:br-count} of \cref{alg:br-rounds}
ensures that $\log_2 m\leq\delta t$. Taking logarithms and using
$\log_2(1+\delta)\leq\delta/\ln 2<2\delta$, we obtain
\[
  j\leq\log_2 m+t\log_2(1+\delta)<3\delta t.
\]

With $b_{\mathrm{BR}}=O(k)$ and $|V(H)|=O(k^2n)$, \cref{E-BR} gives a
tree decomposition of width $O(k\delta^{-1}\log(kn))$ in each round.
\end{proof}

\subsubsection{Witnesses for \texorpdfstring{$F_2$}{F2} and Vertex Frequencies}
We now give the rule for choosing witnesses from $C$ in line~\ref{line:br-witness} of
\cref{alg:br-rounds} and form $F_{2,i}$ from the witnesses of the edges of $K^{(i)}$.
We show that $H/H_{F_{2,i}}$ satisfies the width bound in \cref{it:br-width}
and use \cref{L-Doubling} to bound how often a fixed vertex of $G$ lies in $N[F_{2,i}]$.

\begin{figure}[htbp]
\centering
\includegraphics{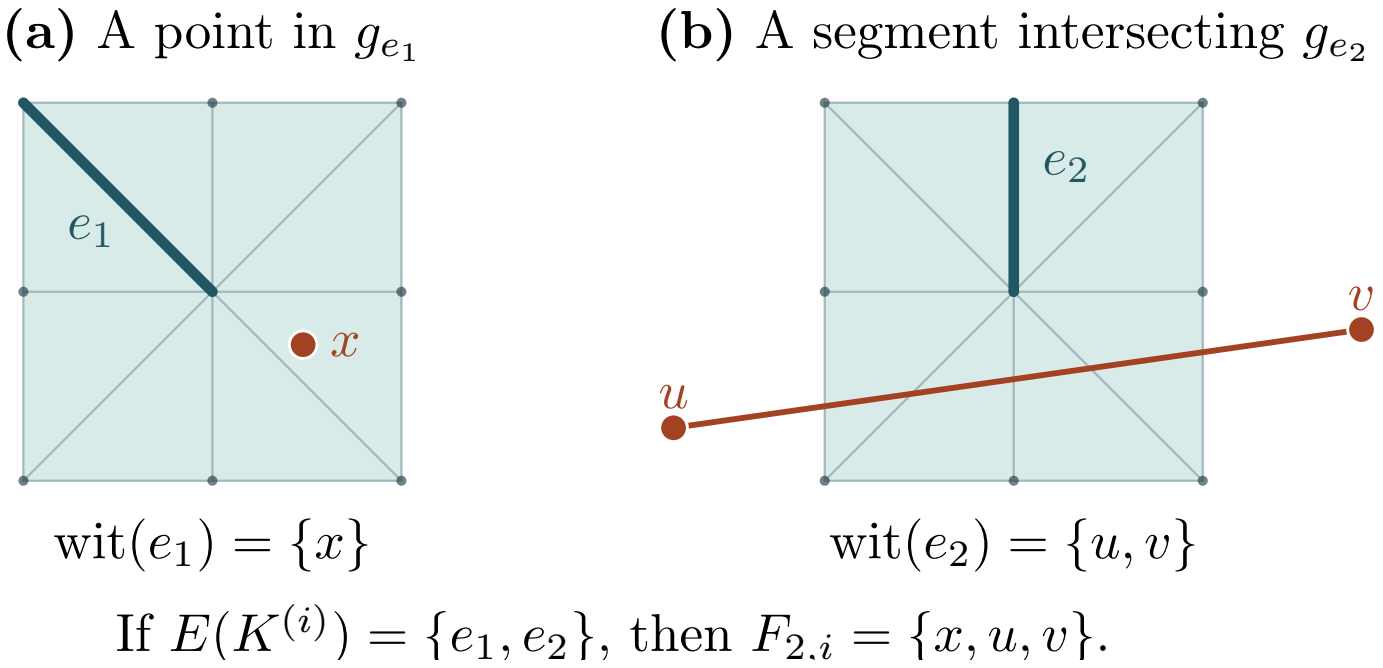}
\caption{The bold edges $e_1$ and $e_2$ belong to $H_C$. In (a), the shaded
cell contains $x\in C$. In (b), $uv$ is an edge of $G[C]$ whose segment
crosses the shaded cell below $e_2$. Both endpoints lie outside the cell.}
\label{fig:definition8-witnesses}
\end{figure}

\begin{definition}[Witnesses for backbone edges]\label{D-Witness}
For an edge $e$ of $H_C$, its \emph{witnesses} are vertices of $C$ chosen
as follows. Take a cell $g_e$ in the cell set of $C$ with $e\subseteq g_e$.
By \cref{D-CellSet}, $g_e$ contains a point of $C$ or intersects the segment
of an edge of $G[C]$. Choose one such point or both endpoints of one
such edge (see \cref{fig:definition8-witnesses}). The set $\wit(e)$ of
chosen vertices therefore satisfies $|\wit(e)|\leq2$. Put
\[
F_{2,i}=\bigcup_{e\in E(K^{(i)})}\wit(e).
\]
\end{definition}

\begin{lemma}[Contracting the subgraph defined by the witnesses]\label{L-WitnessContraction}
In each round $i$, the witnesses for the edges of $K^{(i)}$ form a set
$F_{2,i}\subseteq C$ such that $K^{(i)}\subseteq H_{F_{2,i}}$.
For every $F\supseteq F_{2,i}$, the saved decomposition of $H/K^{(i)}$ can be
converted directly to one of $H/H_F$ without increasing its width.
\end{lemma}
\begin{proof}
By \cref{D-CellSet,D-Witness}, each edge $e$ of $K^{(i)}$ lies in
$H_{F_{2,i}}$ because $g_e$ belongs to the cell set of $F_{2,i}$.
Since $K^{(i)}$ has no isolated vertices and $F_{2,i}\subseteq F$,
we have $K^{(i)}\subseteq H_{F_{2,i}}\subseteq H_F$.

In each bag, replace all vertices contracted into the same vertex by
that vertex. Every edge of $H/H_F$ still has both endpoints in a bag.
The vertices merged into a single vertex form a connected subgraph.
The union of their subtrees is connected because the subtrees of
adjacent vertices intersect. The new bags therefore form a tree
decomposition, and no bag has grown.
\end{proof}

We set $M=16\cdot27^2=11664$.

\begin{lemma}[Vertex frequency across rounds]\label{L-VertexFrequency}
For each $v\in V$,
\[
  |\{i:v\in N[F_{2,i}]\}|\leq3M\delta t.
\]
\end{lemma}
\begin{proof}
Let $E_v$ be the set of edges of $H_C$ with a witness in $N[v]$.
If $v\in N[F_{2,i}]$, then some edge of $K^{(i)}$ has such a witness
by the definition of $F_{2,i}$.

Fix $e\in E_v$ and a witness $x\in N[v]$ of $e$. The cell $g_e$
contains $x$ or intersects a segment of length at most one with
endpoint $x$. Thus every point of $g_e$ is within
$1+1+\sqrt{2}/4<3$ of $v$. The disk of radius $3$ centered at $v$
intersects at most $27$ rows and $27$ columns of cells, since its
projection onto each axis has length $6$ and each cell has side length
$1/4$. Each cell contributes at most $16$ edges.
Thus $|E_v|\leq16\cdot27^2=M$.

By \cref{L-Doubling}, each edge of $E_v$ is selected in fewer than
$3\delta t$ rounds. Hence $v\in N[F_{2,i}]$ in at most $3M\delta t$
rounds.
\end{proof}

\subsection{Combining the Shifts and Contractions}
For each shift $s\in\{0,\ldots,k-1\}^2$ and round $i\in\{1,\ldots,t\}$,
we take $F_{s,i}=F_{1,s}\cup F_{2,i}$ and the block partition $\mathcal B_s$.
We obtain a tree decomposition of $H/H_{F_{s,i}}$ from that of $H/K^{(i)}$.
We enumerate the $k^2t$ pairs $(s,i)$ deterministically, one branch per
pair. When taking averages, we count each pair once, even if two pairs
give the same forced set.

\begin{theorem}[A family of forced sets]\label{T-Force}
Let $C$ be any CDS in the prepared instance and let $0<\delta\leq1/4$ be rational.
We can construct an auxiliary graph $H$ and its connected subgraph
$H_C$ of total size $O(k^2n)$.
The algorithm constructs $k^2t$ branches, where
$t=O(\delta^{-1}\log(kn))$ is the number of rounds. For each branch $(s,i)$,
it computes a set $F_{s,i}\subseteq C$, a block
partition $\mathcal B_s$ satisfying block isolation with $F_{s,i}$, and a tree
decomposition of $J_{s,i}=H/H_{F_{s,i}}$ of width at most
\[
\tau=O(k\delta^{-1}\log(kn)).
\]
Set $\gamma_F=80/k+3M\delta$ and
$\gamma_N=96/k+3M\delta$. For any fixed optimal CDS $O$, at least
one pair $(s,i)$ satisfies
\[
c(F_{s,i})+14c(O\cap N[F_{s,i}])
\leq\gamma_Fc(C)+14\gamma_N\OPT.
\]
The algorithm runs in $k^{O(1)}\delta^{-1}n^{O(1)}$ time.
\end{theorem}
\begin{proof}
By \cref{D-Grid}, $H$ has size $O(k^2n)$. We obtain $H_C$ and the
witnesses in $(kn)^{O(1)}$ time by checking which cells contain vertices
of $C$ or intersect edge segments of $G[C]$. By \cref{L-Skeleton},
$H_C$ is connected. For each pair $(s,i)$, the set
$F_{s,i}=F_{1,s}\cup F_{2,i}\subseteq C$ satisfies block isolation with
$\mathcal B_s$ by \cref{L-Shift}. Since $F_{2,i}\subseteq F_{s,i}$, we
can apply \cref{L-WitnessContraction} to convert the tree decomposition
from \cref{it:br-width} into one of $J_{s,i}$ without increasing its width.

Each shift occurs in $t$ branches and each round in $k^2$ branches.
By \cref{L-Shift}, each $v\in C$ belongs to $F_{1,s}$ for at most $80k$
shifts. By \cref{L-VertexFrequency}, $v$ belongs to $N[F_{2,i}]$ for
at most $3M\delta t$ rounds. Thus $v$ belongs to $F_{s,i}$ in at most
$80kt+3M\delta k^2t=\gamma_F k^2t$ branches.
For each $v\in V$, the same argument with $N[F_{1,s}]$ and the
bound of $96k$ shifts gives at most $\gamma_N k^2t$ branches with
$v\in N[F_{s,i}]$.

Multiplying these bounds by $c(v)$, summing over $C$ and any fixed
$Q\subseteq V$, respectively, and dividing by $k^2t$ gives
\[
  \frac{1}{k^2t}\sum_{s,i} c(F_{s,i})\leq\gamma_Fc(C),\qquad
  \frac{1}{k^2t}\sum_{s,i} c(Q\cap N[F_{s,i}])\leq\gamma_Nc(Q).
\]
Fix an optimal CDS $O$ and take $Q=O$. Adding $14$ times the second
inequality to the first shows that the average of
$c(F_{s,i})+14c(O\cap N[F_{s,i}])$ is at most
$\gamma_Fc(C)+14\gamma_N\OPT$. At least one pair $(s,i)$ satisfies
the claimed bound.

Since $m=O(k^2n)$, $t=O(\delta^{-1}\log(kn))$. A call of \cref{E-BR}
and a weight update take $(k^2n)^{O(1)}$ time. All $k^2$ shifts reuse
the same $t$ calls. For each of the $k^2t$ pairs, taking the union and
mapping the saved bags through the additional contractions also take
$(kn)^{O(1)}$ time. This gives a total running time of
$k^{O(1)}\delta^{-1}n^{O(1)}$.
\end{proof}

\section{Connection Tables}\label{sec:tables}
Consider a branch constructed in \cref{T-Force} with forced set $F$. We seek
additional vertices that dominate $W=V\setminus N[F]$ and, together with
$F$, induce a connected subgraph of $G$. In $J=H/H_F$, each component
of $H_F$ is contracted to a vertex called an \emph{anchor}. Let $A$ be
the set of anchors. For $a\in A$, let $F(a)$ be the vertex set of the
corresponding component of $G[F]$.

For each block $B$ with expanded window $B^+$, we construct one table
for each connected component $\Omega$ of $\interior(B^+)\setminus P(F)$.
Each row specifies a set of vertices in $B^+$ that covers the vertices
of $W$ lying in both $B$ and $\Omega$. It also records the cost of this
set and a partition of the table's anchors describing the connections
guaranteed by the row.

We seek a minimum-cost choice of one row from each table such that
the chosen partitions together connect all anchors.

\subsection{Window Tables and the Choice of Rows}\label{sec:window-tables}

\begin{definition}[Window free regions]\label{D-Regions}
For a block $B$, a \emph{free region} of its expanded window $B^+$ is a
connected component $\Omega$ of $\interior(B^+)\setminus P(F)$.
Write $\overline\Omega$ for its closure.
\end{definition}

\begin{figure}[htbp]
\centering
\includegraphics{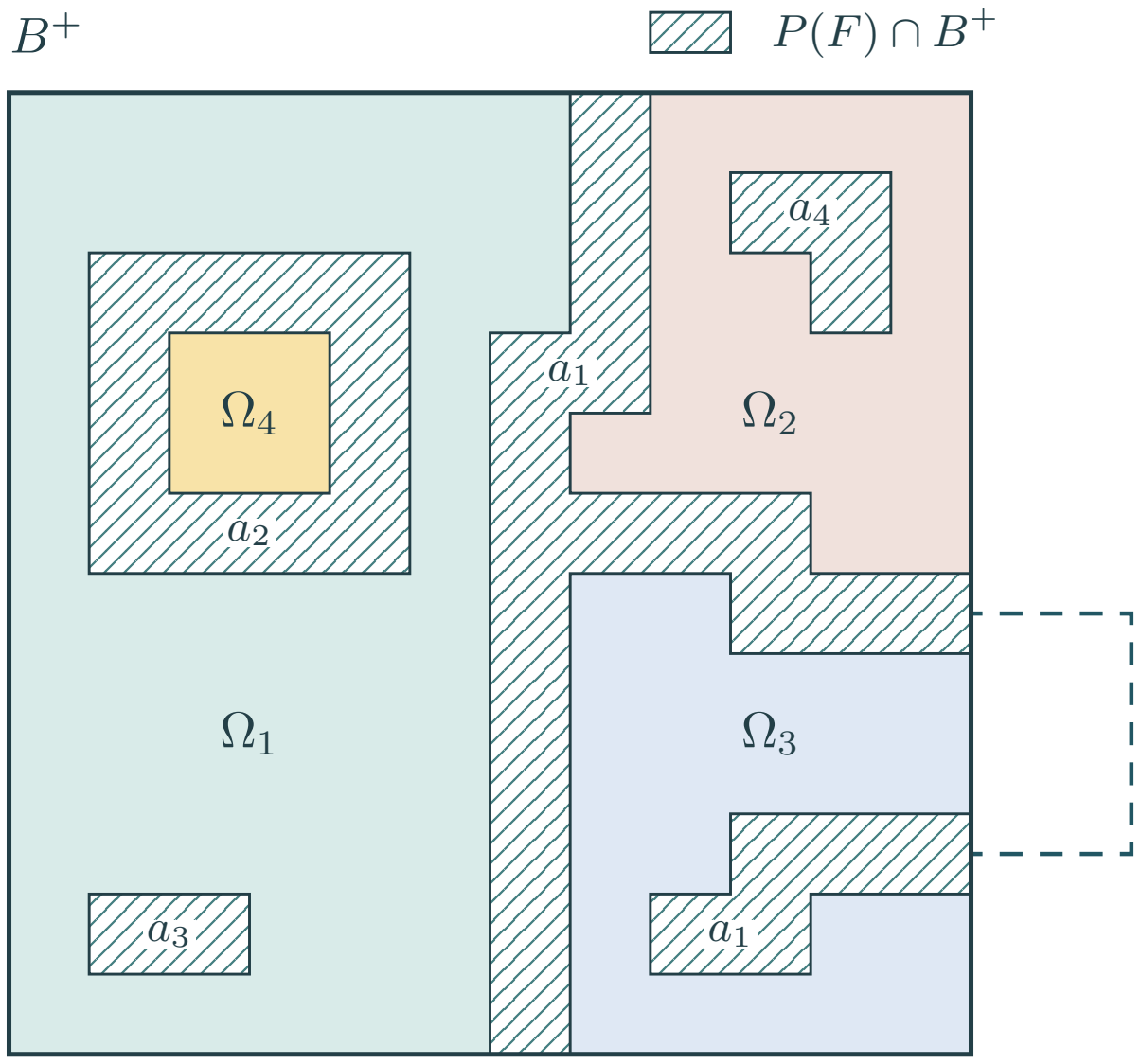}
\caption{Four free regions of an expanded window $B^+$. The boundaries
of the hatched sets follow the edges of the underlying square grid.
We omit the other grid lines. The branching strip separates
$\Omega_1$, $\Omega_2$, and $\Omega_3$. This strip and
the lower-right patch are the two components of $P(F(a_1))\cap B^+$.
We show the boundary of $P(F(a_1))$ only inside the window. The dashed
line indicates that the two pieces are connected outside $B^+$.
The ring labeled $a_2$ encloses $\Omega_4$. The patches labeled $a_3$
and $a_4$ form holes in $\Omega_1$ and $\Omega_2$, respectively.}
\label{fig:single-window-regions}
\end{figure}

\begin{definition}[Anchor set of a free region]\label{D-BoundaryAnchors}
For a free region $\Omega$ of an expanded window $B^+$, the \emph{anchor set}
of $\Omega$ is the set $A_{B,\Omega}$ that contains exactly the anchors $a\in A$
for which $P(F(a))$ and $\overline\Omega$ intersect in the interior of $B^+$, i.e.,
\[
A_{B,\Omega}
=\{a\in A:P(F(a))\cap\overline\Omega\cap\interior(B^+)\neq\varnothing\}.
\]
\end{definition}

We keep all holes of the region. In \cref{fig:single-window-regions},
the anchor set of $\Omega_1$ is $\{a_1,a_2,a_3\}$. The closure of
$\Omega_3$ intersects both pieces labeled $a_1$ in the window interior, so its
anchor set is $\{a_1\}$.
Regions from different windows may overlap or coincide. In the following definition,
we index each table by its block and its region.

\begin{definition}[Tables in an expanded window]\label{D-TableCalls}
For a free region $\Omega$ in the expanded window $B^+$ of a block $B$,
the \emph{connection table} $T_{B,\Omega}$ is a table whose rows describe
ways to cover the \emph{demand set} $W_{B,\Omega}=W\cap B\cap\Omega$
with vertices in $B^+$. The $i$th row records the selected
vertex set $S_i\subseteq V\setminus F$, the \emph{row cost} $c(S_i)$, and a partition
$\pi_i$ of the anchor set $A_{B,\Omega}$. If two anchors
$a_1,a_2\in A_{B,\Omega}$ lie in the same block of $\pi_i$, then
$F(a_1)$ and $F(a_2)$ are connected in $G[F\cup S_i]$.
\end{definition}

If $F=\varnothing$, all vertices lie in one block by \cref{L-BlockLocality}.
We enumerate only nonempty connected sets (\cref{sec:enumerating-cores})
and proceed directly to the covering step (\cref{sec:covering-table-demands}).
We return the cheapest CDS found, whose cost is at most $(1+\eta)\OPT$.
Henceforth we assume $F\ne\varnothing$.

For each pair $(B,\Omega)$, we construct $T_{B,\Omega}$ by calling
$\ConstructTable(B^+,\Omega,W_{B,\Omega})$ as described in
\cref{sec:table-cores}.

\begin{lemma}[Unique demand assignment]\label{L-CallFamily}
Taken over all blocks $B$, the demand sets $W_{B,\Omega}$ of the free
regions $\Omega$ in $B^+$ are pairwise disjoint and have union $W$.
Moreover, any two vertices of $W$ that are adjacent in $G$ belong to
the same demand set.
\end{lemma}
\begingroup
\begin{proof}
Every $w\in W$ belongs to a unique block $B(w)$. It lies in the
interior of $B(w)^+$ and outside $P(F)$ by \cref{C-ResidualSeparation}.
It therefore belongs to exactly one free region of this window.
These two choices determine its unique demand set.

For adjacent $u,v\in W$, \cref{L-BlockLocality} puts $[u,v]$ in one
block. By \cref{C-ResidualSeparation}, the segment avoids $P(F)$.
It thus joins $u$ to $v$ in the same free region of that block's window.
\end{proof}
\endgroup

A region may contain demands assigned to a different block. Even a
table with no demands of its own can connect two anchors, so we keep it.

Choose one row from each table. Write $S_{B,\Omega}$ for the vertex
set in the chosen row and $\widehat\pi_{B,\Omega}$ for its partition
extended to $A$ by adding each missing anchor as a singleton.
Starting with the singleton partition of $A$, take the join of all
extended partitions. The choice is \emph{feasible} if and only if
the join has one block. The minimum total row cost is
\[
 J_F^*=\min\left\{\sum_{B,\Omega}c(S_{B,\Omega})\ \middle|\,
 \text{one row per table},\quad
 \bigsqcup_{B,\Omega}\widehat\pi_{B,\Omega}=\{A\}\right\}.
\]
If no feasible choice exists, set $J_F^*=+\infty$.
A vertex in several chosen rows contributes its cost to each row.
When recovering a solution, we take the union of the chosen sets
with $F$, so we pay for each vertex only once.

We address three questions in turn.
\begin{enumerate}[leftmargin=*,nosep,label={\arabic*.}]
\item How do we construct the tables and recover a CDS from a feasible choice?
  (\cref{sec:table-cores})
\item How can we bound $J_F^*$ using an optimal CDS? (\cref{sec:row-cost-bound})
\item For fixed $\varepsilon$, how can we compute $J_F^*$ in polynomial time?
  (\cref{sec:global})
\end{enumerate}

\subsection{Table Construction}\label{sec:table-cores}

We first describe how $\ConstructTable$ builds a single table $T_{B,\Omega}$.

\subsubsection{Enumerating Cores}\label{sec:enumerating-cores}

We need cores that preserve connections and leave enough candidates
to cover the remaining demands. Part~(iv) below ensures the latter.

\begin{lemma}[A bound on the number of core vertices per cell]\label{L-Core}
For every optimal CDS $O$, there is a set $O'\subseteq O$ with the
following properties.
\begin{enumerate}[label=\textup{(\roman*)},ref=\thelemma(\roman*),leftmargin=*,nosep]
\item\label[lemma]{it:core-cell-bound} Each cell contains at most $162$ vertices of $O'$.
\item\label[lemma]{it:core-connected} $G[F\cup O']$ is connected.
\item\label[lemma]{it:core-cell-representative} Every cell containing a vertex of
  $O$ contains a vertex of $O'$.
\item\label[lemma]{it:core-table-representative} For every cell $g$ and table $T_{B,\Omega}$,
\[
O\cap g\cap N[W_{B,\Omega}]\ne\varnothing
 \ \Longrightarrow\
 O'\cap g\cap N[W_{B,\Omega}]\ne\varnothing.
\]
The two vertices may cover different demands of the same table.
\end{enumerate}
\end{lemma}
\begingroup
\begin{proof}
We construct $O'$ in three steps. First choose one vertex of $O$ in
each cell containing a vertex of $O$. This ensures
\cref{it:core-cell-representative}.

Next, for each pair of distinct cells joined by an edge of $G[F\cup O]$,
choose one such edge and add its endpoints outside $F$ to $O'$.
Since $O$ is connected and dominates $F$, the graph $G[F\cup O]$ is
connected. Identifying the vertices in each occupied cell gives a
connected graph on the cells. Every such cell still contains a vertex
of $F\cup O'$, and every chosen edge still has both endpoints in
$F\cup O'$. The vertices within a cell form a clique, so these edges
connect $G[F\cup O']$.

Finally, for each cell $g$ containing a vertex of $O$, perform the
following operation. For each cell $h$, possibly $g$ itself, in
which some vertex of $O\cap g$ covers a demand in $W\cap h$, add one
such vertex of $O\cap g$ to $O'$. All demands in $h$ belong to the
same table by \cref{L-CallFamily}, since they form a clique. Thus if
$O\cap g$ covers a demand of a table, the vertex chosen for the cell
of that demand also covers a demand of the same table. This proves
\cref{it:core-table-representative}. Each added vertex shares its cell
with a vertex chosen in the first step, so connectivity is preserved.

The second step adds at most one vertex in $g$ for each of the $80$
other cells in the $9\times9$ array centered at $g$. The last step
uses at most $81$ cells, including $g$. We therefore choose at most
$1+80+81=162$ vertices per cell.
\end{proof}
\endgroup

For $F=\varnothing$ in \cref{sec:window-tables}, the first two steps
already give a connected set $O'$. Since $O\setminus O'$ covers
$V\setminus N[O']$ using only cells occupied by $O'$, the covering step
in \cref{sec:covering-table-demands} adds at most $(1+\eta)c(O\setminus O')$
to $c(O')$.

Using the bound from \cref{it:core-cell-bound}, the procedure enumerates the
\emph{cores} for $T_{B,\Omega}$, namely all sets
\[
K\subseteq W_{B,\Omega}\cup(N(F)\cap B^+),\qquad
|K\cap g|\leq 162\quad\text{for every window cell }g.
\]
Note that vertices of $K$ in $N(F)$ may lie anywhere in $B^+$,
including in $P(F)$ or elsewhere outside $\Omega$. Likewise, paths from
these vertices to $F$ may extend outside $\Omega$.

\subsubsection{Identifying Feasible Cores}\label{sec:testing-core-connectivity}

For each core $K$, the connected components of
\[ G\left[K\cup\bigcup_{a\in A_{B,\Omega}}F(a)\right] \]
induce a partition $\pi_{B,\Omega}(K)$ of $A_{B,\Omega}$.

We call a core $K$ \emph{feasible} if every connected component of $G[K]$
has a neighbor in $F(a)$ for some anchor $a\in A_{B,\Omega}$.
Otherwise, some component of $G[K]$ cannot reach $F$ in the subgraph
used to compute the partition, so we discard $K$.

\begin{lemma}[Connections to $F$]\label{L-RealAttachment}
For a feasible core $K$ and any two anchors $a_1$ and $a_2$ in the same
block of $\pi_{B,\Omega}(K)$, the sets $F(a_1)$ and $F(a_2)$ are connected
in $G[F\cup K]$.
\end{lemma}
\begingroup
\begin{proof}
The two sets lie in the same component of the graph used to define
$\pi_{B,\Omega}(K)$. This graph is a subgraph of $G[F\cup K]$, so
the path connecting them is present there as well.
\end{proof}
\endgroup

\subsubsection{Covering the Remaining Demands}\label{sec:covering-table-demands}

For each feasible core $K$, let $R_{B,\Omega}(K)=W_{B,\Omega}\setminus N[K]$
be the set of \emph{remaining demands} of this table. To cover them, we use
vertices that share a cell with a vertex of $K$.
Since the vertices in each cell form a clique, every vertex we add
is adjacent to a vertex of $K$. The set of \emph{candidate vertices} is
\[
X_B(K)=\{x\in V\cap B^+:K\cap g(x)\ne\varnothing\}.
\]
Discard $K$ if $X_B(K)$ does not cover all remaining demands.
Otherwise, run the covering algorithm of \cref{E-WC} with accuracy $\eta$,
using $R_{B,\Omega}(K)$ as the demand points and the vertices of
$X_B(K)$ as the candidate centers. Let $D_{B,\Omega}(K)$ be its output
vertex set. We then keep only the vertices in this set that cover
at least one remaining demand.

\begin{lemma}[Completing the cover for one core]\label{L-CoreCover}
Let $K$ be a feasible core, and write $R=R_{B,\Omega}(K)$ and
$X=X_B(K)$. If $Y\subseteq X$ covers $R$, the procedure obtains
a set $D=D_{B,\Omega}(K)$ with $c(D)\leq(1+\eta)c(Y)$, and $K\cup D$
covers $W_{B,\Omega}$. Each vertex of $D$ has a neighbor in $K$.
\end{lemma}
\begingroup
\begin{proof}
Since $Y$ covers $R$, the coverage test succeeds and
$\OPTcov(R,X)\leq c(Y)$. By \cref{E-WC}, the returned set costs at
most $(1+\eta)c(Y)$. Removing vertices that cover no member of $R$
preserves this bound and the coverage of $R$. The other demands
already lie in $N[K]$.

No vertex of $F\cup K$ covers a member of $R$, since
$R\subseteq W\setminus N[K]$. Thus $D$ is disjoint from $F\cup K$.
Each vertex of $D$ shares a cell with a vertex of $K$ by the
definition of $X_B(K)$ and hence has a neighbor in $K$.
\end{proof}
\endgroup

\subsubsection{Selecting a Row for Each Partition}\label{sec:selecting-table-rows}
Let $K$ range over the enumerated feasible cores for which
$X_B(K)$ covers $R_{B,\Omega}(K)$. For each partition $\pi$
induced by one of these cores, we retain the \emph{table value}
\[
T_{B,\Omega}(\pi)=\min_{K:\,\pi_{B,\Omega}(K)=\pi}
\bigl[c(K)+c(D_{B,\Omega}(K))\bigr].
\]
Here $D_{B,\Omega}(K)$ is the cover obtained for $K$. We omit all other
partitions. Different partitions have separate rows even when the selected
vertex sets are the same.

\begin{lemma}[Retaining a row for a partition]\label{L-RetainedRow}
Consider the $i$th row of $T_{B,\Omega}$, with selected vertex set $S_i$
and partition $\pi_i$.
If a feasible core $K$ induces $\pi_i$ and $X_B(K)$ covers
$R_{B,\Omega}(K)$, then $c(S_i)\leq c(K)+c(D_{B,\Omega}(K))$.
If two anchors $a_1$ and $a_2$ lie in the same block of $\pi_i$, then
$F(a_1)$ and $F(a_2)$ are connected in $G[F\cup S_i]$.
\end{lemma}
\begingroup
\begin{proof}
The given core $K$ is among those considered for $\pi_i$. The core
chosen for the row minimizes the sum of its cost and the cost of its
cover. Their union $S_i$ costs at most this sum, which gives the
inequality. By \cref{L-RealAttachment}, the chosen core already
connects the sets corresponding to any two anchors in one block of
$\pi_i$. Adding the cover preserves these paths.
\end{proof}
\endgroup

\subsubsection{Recording the Rows}\label{sec:recording-table-rows}

For the $i$th row, let $K_i$ be the core selected for $\pi_i$ and let
$D_i=D_{B,\Omega}(K_i)$ be its cover. Then $S_i=K_i\cup D_i$.
We store the following two items for this row.
\begin{enumerate}[leftmargin=*,nosep]
\item The triple $(\pi_i,c(S_i),S_i)$ giving the partition, row cost,
and selected vertex set.
\item The core $K_i$ and its cover $D_i$.
\end{enumerate}
Since $K_i$ and $D_i$ are disjoint, we have
\[
c(S_i)=c(K_i)+c(D_i)=T_{B,\Omega}(\pi_i).
\]

For each table, we further store a single copy of its window, region,
demand set, and anchor set.

To bound the number of anchors of $T_{B,\Omega}$, take the centers of the
cells whose interiors lie in $\Omega$ and the midpoints of the sides shared
by two such cells. The window contains $(k+40)^2$ cells, so there are at most
that many centers and at most $2(k+40)^2$ such midpoints.
For each $a\in A_{B,\Omega}$, one of these cells touches $P(F(a))$ in
$\interior(B^+)$ along a side or at a corner. The corner or side midpoint
belongs to $H_{F(a)}$ and is
adjacent to the cell center in $H$. Thus $a$ has a neighbor among these grid
vertices in $J$. Each of the at most $3(k+40)^2$ grid vertices
lies outside $H_F$ and has degree at most eight in $J$. Hence
$|A_{B,\Omega}|\le 24(k+40)^2$. Let $B_k=\Bell\bigl(24(k+40)^2\bigr)$,
where $\Bell(q)$ is the number of partitions of a $q$-element set.

The following theorem summarizes the properties of a single table.

\begin{theorem}[Soundness and size of one table]\label{T-Table}
The following hold for the $i$th row of any table constructed by
\textup{\ConstructTable}.
\begin{enumerate}
\item $S_i\subseteq V\setminus F$ covers $W_{B,\Omega}$, and every
vertex of $S_i$ can reach $F$ in $G[F\cup S_i]$.
\item $\pi_i$ partitions the table's anchor set. For anchors $a$ in any
one block of $\pi_i$, the sets $F(a)$ are pairwise connected in $G[F\cup S_i]$.
Sets indexed by anchors in different blocks may also be connected in this graph.
\end{enumerate}
Every table has at most $24(k+40)^2$ anchors and
contains at most one row per partition, hence at most $B_k$ rows.
\end{theorem}
\begingroup
\begin{proof}
Every component of $G[K_i]$ has a neighbor in $F$ by feasibility.
By \cref{L-CoreCover}, $K_i\cup D_i$ covers $W_{B,\Omega}$ and each
vertex of $D_i$ has a neighbor in $K_i$. Neither set contains a
vertex of $F$, since $K_i$ is a core and each vertex kept in $D_i$
covers a demand outside $N[F]$. Thus every vertex of $S_i$ reaches
$F$. The partition is induced by $K_i$ on $A_{B,\Omega}$, and
\cref{L-RetainedRow} gives the asserted connections. Paths through
other components of $G[F]$ or through $D_i$ may give further connections.

To verify the contact count above, take
$z\in P(F(a))\cap\overline\Omega\cap\interior(B^+)$ for a listed
anchor $a$. Points in free cell interiors of $\Omega$ approach $z$.
There are finitely many cells in the window, so one such cell contains
$z$ in its closure. It shares a side or a corner with a cell of
$P(F(a))$. Its center is therefore adjacent to $a$ in $J$.
The degree bound above gives at most $24(k+40)^2$ anchors. Since the
procedure keeps at most one row per partition, there are at most
$B_k$ rows.
\end{proof}
\endgroup

The rows cover $W$, each selected vertex reaches $F$, and the join
connects all anchors. Thus we can recover a CDS from a feasible choice.

\begin{lemma}[Reconstruction from the selected rows]\label{L-Recover}
Any feasible choice yields a CDS $S$ with
\[
  S=F\cup\bigcup_{B,\Omega} S_{B,\Omega},
  \qquad
  c(S)\leq c(F)+\sum_{B,\Omega}c(S_{B,\Omega}).
\]
In particular, if a feasible choice exists, one of minimum total row
cost yields a CDS $S_F$ with $c(S_F)\leq c(F)+J_F^*$.
\end{lemma}
\begingroup
\begin{proof}
The set $F$ dominates $N[F]$. By \cref{L-CallFamily,T-Table}, every
vertex of $W$ is covered by the row chosen for its demand set.
Hence $S$ dominates $V$.

If two anchors are in the same block of a chosen partition,
\cref{T-Table} gives a path in $G[S]$ between the corresponding
components of $G[F]$. Paths from different rows can be joined within
a common component of $G[F]$. Since the join has one block, all
vertices of $F$ lie in one component of $G[S]$. Every selected vertex
reaches $F$ by \cref{T-Table}, so $G[S]$ is connected.

Taking the union counts each vertex only once. Nonnegative costs give
the first inequality, and minimizing the sum of the row costs gives
$c(S_F)\leq c(F)+J_F^*$.
\end{proof}
\endgroup

\subsubsection{The Table Family and Its Construction Time}\label{sec:table-family}

\Cref{alg:tables} applies $\ConstructTable$ to every free region of
every expanded window, including regions with no demands.

\begin{algorithm}[htbp]
\caption{Build the connection tables}\label{alg:tables}
\begin{algorithmic}[1]
\Require A prepared instance $\mathcal I$, a pair $(F,\mathcal B)$ satisfying block isolation, the block size $k$, $0<\eta<1$, and $H$.
\Ensure The anchors $A$, their corresponding components $F(a)$, and the tables.
\State Compute $N[F],W,P(F),H_F$ and identify the components $F(a)$ and their anchors.\label{line:tab-init}
\For{$B\in\{B(v):v\in V\}$}\label{line:tab-block}
  \State Generate $B^+$ and all its free regions.
  \For{each such region $\Omega$}\label{line:tab-region}
    \State Set $W_{B,\Omega}=W\cap B\cap\Omega$ and compute the anchor set $A_{B,\Omega}$.\label{line:tab-list}
    \State Build $T_{B,\Omega}$ by calling $\ConstructTable(B^+,\Omega,W_{B,\Omega})$, also when $W_{B,\Omega}=\varnothing$.\label{line:tab-build}
  \EndFor
\EndFor
\State \Return $A$, the components $F(a)$, and the tables.\label{line:tab-return}
\end{algorithmic}
\end{algorithm}

Line~\ref{line:tab-init} of \cref{alg:tables} computes $W$ and identifies
the anchors. Lines~\ref{line:tab-block}--\ref{line:tab-region} visit
each block and the free regions of its window.
For each region, line~\ref{line:tab-list} assigns its demands and finds its anchors
by checking the sides and corners of its cells for contacts in $\interior(B^+)$.
Line~\ref{line:tab-build} builds its table.
Line~\ref{line:tab-return} returns the anchors, their components, and the tables.

\begin{lemma}[Table construction time and number of rows]\label{L-LocalTime}
\Cref{alg:tables} constructs all the connection tables in
$n^{O(k^2+\eta^{-9})}$ time and retains at most $n(k+40)^2B_k$ rows in total.
\end{lemma}
\begingroup
\begin{proof}
Grouping input vertices by their blocks produces at most $n$ windows.
For any input vertex $v$ in $B$, all $(k+40)^2$ cells of $B^+$ lie
within $k+20$ rows and columns of $g(v)$.
Mark the cells of $P(F)$. The free regions are
obtained by traversing unmarked cells across shared sides. Indeed,
a path in the open complement can be perturbed there to avoid grid
corners, and the centers of two free cells sharing a
side are joined through its midpoint.
Each region contains a cell interior, so there are at most
$n(k+40)^2$ tables. For each region, inspect the sides and corners
of its cells in $\interior(B^+)$, including those on hole boundaries.
The components of $P(F)$ encountered there give precisely the anchors of the region.
Grouping the vertices and these incidence tests take
$(kn)^{O(1)}$ time.

In a cell containing $n_g$ eligible vertices, each choice of up to $162$
vertices can be written as a sorted list padded with a blank symbol.
There are at most $(n_g+1)^{162}$ such lists. Over one window this gives
at most $(n+1)^{162(k+40)^2}=n^{O(k^2)}$ candidates for $n\ge2$.
For each, graph searches test feasibility and compute its partition.
Using $G$ and the occupied cells, we find the remaining demands and
candidate vertices and test coverage in $(kn)^{O(1)}$ time. At most one call of \cref{E-WC}
is needed. With at most $n$ demands and $n$ centers, it takes
$n^{O(\eta^{-9})}$ time. Group the results by partition and keep a minimum for
each group. Only partitions actually obtained need to be stored.
Multiplying by the number of windows and regions gives the stated time.
There are at most $B_k$ retained rows per table by \cref{T-Table},
which proves the second bound.
\end{proof}
\endgroup

\subsection{Bounding the Minimum Total Row Cost}\label{sec:row-cost-bound}
To bound $J_F^*$, fix an optimal CDS $O$ and take any set $O'\subseteq O$
satisfying \cref{L-Core}. We use these sets only in the analysis.
Since $G[F\cup O']$ is connected, a natural idea is to put each vertex
of $O'\setminus F$ in just one core. This would give a total core
cost of $c(O'\setminus F)\leq\OPT$.

The resulting partitions need not connect all anchors, since each table
records connections only among its own anchors. In
\cref{fig:shared-core-vertex}, all vertices lie in one block $B$.
The only vertex outside $F$ is $u\in O'$, which has a neighbor in each
of the three components of $G[F]$. The ring $P(F(a_2))$ separates the
two free regions $\Omega_1$ and $\Omega_2$. Their tables
$T_1=T_{B,\Omega_1}$ and $T_2=T_{B,\Omega_2}$ have anchor sets
$\{a_1,a_2\}$ and $\{a_2,a_3\}$, respectively.

Since $u\in N(F)\cap B^+$, either core may contain $u$. If only the
core of $T_1$ contains $u$, the join of the two partitions leaves $a_3$
in a singleton block. If only the core of $T_2$ contains $u$, $a_1$
remains a singleton. With $u$ in both cores, $T_1$ connects $a_1$ to
$a_2$ and $T_2$ connects $a_2$ to $a_3$. The join now has a single
block, and the total core cost is $2c(u)$.

\begin{figure}[htbp]
\centering
\includegraphics{Figures/shared-core-vertex.tex}
\caption{Using the same vertex in two cores. The hatched cells form $P(F)$.
The segments show the edges incident to $u$. Each outline on the right
encloses one block of the join.}
\label{fig:shared-core-vertex}
\end{figure}

We allow cores to overlap. Index the tables by $j$. For $T_j=T_{B_j,\Omega_j}$,
write $W_j$, $A_j$, and $\pi_j(K)$ for its demands, anchors, and the
partition induced by $K$. Extend partitions to $A$ before joining them.

\paragraph{Vertices that cover a demand.}
Start the core of table $j$ with
\[
  Q_j=O'\cap N[W_j].
\]
By \cref{it:core-table-representative}, every cell from which $O$
covers a demand of this table contains a vertex of $Q_j$. This makes
the other vertices of that cell available for the remaining demands.
Write $O'_0=O'\cap W$ and $O'_1=O'\cap N(F)$. A vertex of $O'_0$
belongs only to the set $Q_j$ of its own table by \cref{L-CallFamily}.
A vertex of $O'_1$ may belong to several such sets. In
\cref{fig:shared-core-vertex}, both demand sets are empty, so neither
$Q_1$ nor $Q_2$ contains $u$. We still need $u$ in both cores.

\paragraph{Vertices needed for connections.}
For each $u\in O'_1$, let $N_u$ consist of the anchors $a$ for which
$u$ has a neighbor in $F(a)$. We want to connect all anchors in $N_u$.
We also need to preserve connections through edges between vertices
of $O'_1$. To limit how often we use the same vertex, it suffices to
preserve the edges of a spanning tree of $G[F\cup O']$.

Take a Euclidean minimum spanning tree $T$ on $F\cup O'$. Any edge
longer than one could be replaced across its cut by an edge of
$G[F\cup O']$. Two edges meeting at an angle below $60^\circ$ would
allow a shorter edge between their other endpoints to replace the
longer one. Thus $T$ has maximum degree at most six.

To find a table containing two anchors, follow a polygonal path in
the interior of an expanded window. Between successive visits to
distinct components of $P(F)$, the open subpath lies in one free
region. Its closure touches both components, so both anchors belong
to the table of that region. A contact at a single point counts.
If an edge segment meets
$P(F(a))$, at least one endpoint belongs to $N[F(a)]$ by
\cref{C-ResidualSeparation}.

Start with $L_j=\varnothing$ for every table. We add vertices to these
sets in two steps.
\begin{enumerate}[leftmargin=*,nosep,label={\arabic*.}]
\item For each $u\in O'_1$, choose a neighbor $f_a\in F(a)$ for
each $a\in N_u$. These neighbors are pairwise nonadjacent, so the
angles at $u$ exceed $60^\circ$ and $|N_u|\leq5$. Follow the paths
$f_a,u,f_b$ in $B(u)^+$ for all pairs in $N_u$. Every component
visited corresponds to an anchor in $N_u$. Successive distinct
anchors give pairs that occur together in a table. These pairs
form a connected graph on $N_u$. For each edge of a spanning tree
of this graph, choose one occurrence of the pair along a path
in $B(u)^+$ and add $u$ to $L_j$ for the corresponding region.
At most four additions suffice.
\item For each edge $uv$ of $T$ within $O'_1$, the two sets $N_u$
and $N_v$ are already connected to one another if they intersect.
Otherwise follow $f_a,u,v,f_b$ from a neighbor of $u$ in $F(a)$ to
a neighbor of $v$ in $F(b)$. The path stays within distance two of
$u$, hence inside $B(u)^+$. It visits only anchors in $N_u\cup N_v$.
At a transition from $N_u$ to $N_v$, add both $u$ and $v$ to $L_j$
for the table of the corresponding region. This connects both sides via
$uv$ and uses each vertex at most six times.
\end{enumerate}

\begin{lemma}[Cost of preserving the connections through $O'_1$]\label{L-ConnectionRepresentation}
There are sets $L_j\subseteq O'_1\cap B_j^+$ such that each vertex
of $L_j$ has a neighbor in $F(a)$ for some $a\in A_j$.
In the join of the partitions $\pi_j(L_j)$, all anchors of $N_u$
lie in one block for each $u\in O'_1$, as do those of $N_u\cup N_v$
for each edge $uv$ of $T$ within $O'_1$. Each $u$ occurs in at most
ten sets $L_j$, so $\sum_j c(L_j)\leq10c(O'_1)$.
\end{lemma}
\begingroup
\begin{proof}
We verify the two steps above. By \cref{it:core-connected}, the
spanning tree $T$ uses only edges of $G[F\cup O']$. The sets $P(F(a))$
are pairwise disjoint by \cref{L-CellSetComponents}. Along any of the
polygonal paths used in the construction, the portions in $P(F)$
form a finite union of closed intervals and single points, since
$P(F)$ is a finite union of cells. Between consecutive visits to
distinct components the intervening open subpath lies in one free
region. Both contacts are in the window interior, so its table
lists both anchors by \cref{D-BoundaryAnchors}.

On a segment $[u,f_a]$, a visit to $P(F(b))$ with $b\ne a$ implies
$u\in N(F(b))$ by \cref{C-ResidualSeparation}, since
$f_a\notin N[F(b)]$ and $u\notin F$. Thus the path $f_a,u,f_b$
visits only anchors of $N_u$. Its successive distinct anchors give
a walk from $a$ to $b$ in the graph of pairs described above.
For each edge of the spanning tree of this graph, the vertex $u$
alone connects the two corresponding components of $G[F]$. Adding $u$
to the sets $L_j$ chosen for these edges therefore connects all of $N_u$
in the join.

For a tree edge $uv$ with $N_u\cap N_v=\varnothing$, any component
met by $[u,v]$ has an anchor in $N_u\cup N_v$, again by
\cref{C-ResidualSeparation}. The path from $f_a$ to $f_b$ thus has
a transition from some $a'\in N_u$ to some $b'\in N_v$.
The corresponding table lists both anchors. Adding $u,v$ to its
$L_j$ connects $F(a')$ to $F(b')$ through the edge $uv$. If the sets
intersect, the first step already connects their union. All these
paths lie within distance two of $u$ and hence in $\interior(B(u)^+)$.
Each added vertex is in the window and has a neighbor in a listed
component. Since $L_j\subseteq O'_1$, the cell bound in \cref{L-Core}
holds throughout. Thus each $L_j$ is a feasible core, and additions
preserve the connections already obtained.

For two nonadjacent neighbors at distances $s\leq r\leq1$ from $u$,
an angle of at most $60^\circ$ would give squared distance at most
$r^2+s^2-rs\leq1$ between them. Thus $|N_u|\leq5$. The first step
uses $u$ at most $|N_u|-1\leq4$ times, and the second at most
$\deg_T(u)\leq6$ times. Counting each occurrence gives
$\sum_j c(L_j)\leq10c(O'_1)$.
\end{proof}
\endgroup

\begin{definition}[Target cores]\label{D-ComparisonCore}
The \emph{target core} of table $j$ is $K_j^*=Q_j\cup L_j$.
\end{definition}

\paragraph{Feasibility and connectivity.}
To see how a vertex $u\in Q_j\cap O'_1$ reaches a listed anchor,
follow the path from a demand adjacent to $u$ through $u$ to a
neighbor in $F$. The first contact with $P(F)$ identifies an anchor $a$ of
this table. By \cref{C-ResidualSeparation}, $u$ has a neighbor in $F(a)$.

\begin{lemma}[Connections to the anchors of a table]\label{L-AttachmentCost}
For each table $j$, the set $Q_j$ is a feasible core.
Each $u\in Q_j\cap O'_1$ has a neighbor in $F(a)$ for some $a\in A_j$.
\end{lemma}
\begingroup
\begin{proof}
A vertex of $Q_j$ lies in $N[W_j]$, so it is outside $F$ and belongs
to $B_j$ by \cref{L-BlockLocality}. By \cref{L-CallFamily},
$Q_j\cap W=O'_0\cap W_j$. Thus $Q_j$
lies in the set from which cores are enumerated and satisfies the
cell bound by \cref{it:core-cell-bound}.

Fix $u\in Q_j\cap O'_1$. Choose a neighbor $w\in W_j$ of $u$ and
a neighbor $f\in F$ of $u$. The path $w,u,f$ lies in
$B_j\subseteq\interior(B_j^+)$ by \cref{L-BlockLocality}. It starts in
$\Omega_j$ and ends in $P(F)$. Its first contact with $P(F)$ lies in
$\overline{\Omega_j}$ and in a unique $P(F(a))$ by
\cref{L-CellSetComponents}. Thus $a\in A_j$. If the contact is on
$[w,u]$, then $w\notin N[F(a)]$ forces $u\in N[F(a)]$ by
\cref{C-ResidualSeparation}. If it is on $[u,f]$, either $f\in F(a)$
or $f\notin N[F(a)]$, and the same conclusion follows. As $u\notin F$,
it has a neighbor in $F(a)$.

It remains to consider a component of $G[O'_0\cap W_j]$. Since
$F\ne\varnothing$ and $G[F\cup O']$ is connected by \cref{L-Core},
this component has a neighbor outside it in $F\cup O'$. No such
neighbor lies in $F$, since $W_j\subseteq W$. If such a neighbor
belonged to $O'_0$, then it would belong to $W_j$ by \cref{L-CallFamily}
and hence to the same component, a contradiction.
All these neighbors therefore lie in $Q_j\cap O'_1$. The preceding
argument now gives a neighbor in a listed component for every
component of $G[Q_j]$.
\end{proof}
\endgroup

Adding $L_j$ preserves feasibility. The bound of $162$ vertices per
cell still holds because the entire union is contained in $O'$.

\begin{lemma}[Target cores are enumerated]\label{L-GroupCompare}
For each table $j$, \textup{\ConstructTable} enumerates $K_j^*$ as
a feasible core, and $K_j^*\cap W=O'_0\cap W_j$.
\end{lemma}
\begingroup
\begin{proof}
By \cref{L-AttachmentCost}, $Q_j$ is feasible. Each vertex of $L_j$
belongs to $N(F)\cap B_j^+$ and has a neighbor in a listed component
by \cref{L-ConnectionRepresentation}. Thus every component of
$G[Q_j\cup L_j]$ still has such a neighbor. Since $Q_j\cup L_j\subseteq O'$,
\cref{it:core-cell-bound} bounds its size in each cell by $162$.
The procedure therefore enumerates $K_j^*$ and finds it feasible.
Finally, $L_j\cap W=\varnothing$ and \cref{L-CallFamily} gives
$Q_j\cap W=O'_0\cap W_j$.
\end{proof}
\endgroup

Each component of $G[O'_0\cap W_j]$ has a neighbor outside it in
$G[F\cup O']$ by connectivity. All such neighbors lie in
$Q_j\cap O'_1$ by \cref{L-CallFamily} and the definition of $W$.
Thus this table connects the anchors reached by these neighbors
within its anchor set.
Together with the connections through $L_j$, this accounts for
every edge of $T$.

We will use the following count twice. For any $x\in N(F)$, choose
one demand adjacent to $x$ from each table in which it covers a
demand. These demands are pairwise nonadjacent by \cref{L-CallFamily}.
Together with a neighbor of $x$ in $F$, they form an independent set
in $N(x)$. The angle bound above allows at most five such neighbors,
so $x$ covers demands of at most four tables.

\begin{lemma}[{Connecting all anchors and bounding the cost of core vertices in $N(F)$}]
\label{L-ConnectionCompare}
The join of the partitions $\pi_j(K_j^*)$ connects all anchors, and
\[
\sum_j c(K_j^*\cap N(F))\leq (4+10)c(O'_1)=14c(O'_1).
\]
\end{lemma}
\begingroup
\begin{proof}
Label each vertex of $F\cup O'$ by a block of the join of the
partitions $\pi_j(K_j^*)$. Give each $f\in F(a)$ the block containing
$a$. For $u\in O'_1$, all anchors of the nonempty set $N_u$ are in
one block by \cref{L-ConnectionRepresentation}, since enlarging $L_j$
to $K_j^*$ preserves its connections. Give $u$ this block.

By \cref{L-CallFamily}, each component of $G[O'_0]$ lies in a single
$W_j$. As shown in the proof of \cref{L-AttachmentCost}, it has at
least one neighbor in $(F\cup O')\setminus O'_0$, and all such
neighbors lie in $Q_j\cap O'_1$. The component and these neighbors
are connected within $G[K_j^*]$ by \cref{L-GroupCompare}. Each
neighbor $u$ reaches a listed anchor in $N_u$ by \cref{L-AttachmentCost}.
All these anchors are therefore in one block of $\pi_j(K_j^*)$.
Give the whole component the common label of its neighbors.

Every edge of $T$ now has equally labeled endpoints. This holds by
construction for edges incident with $O'_0$, and by the definition of
$N_u$ for edges from $u\in O'_1$ to $F$. An edge within $F$ stays in
one component of $G[F]$, and for an edge within $O'_1$ the claim follows
from \cref{L-ConnectionRepresentation}. Since $T$ is connected,
all anchors have the same label.

For the cost bound, each $x\in O'_1$ occurs in at most four sets $Q_j$
by the preceding counting argument and at most ten sets $L_j$ by
\cref{L-ConnectionRepresentation}. Since $K_j^*=Q_j\cup L_j$, each $x$
occurs in at most fourteen target cores. Summing over $x\in O'_1$
gives the stated bound.
\end{proof}
\endgroup

\paragraph{Covering the remaining demands.}
Let $R_j=W_j\setminus N[K_j^*]$ and $Y_j=O\cap N[R_j]$.
Every vertex of $O'$ that covers a demand in $W_j$ is already in
$Q_j$. Consequently no vertex of $O'$ can cover a remaining demand.
By \cref{it:core-table-representative}, each vertex of $Y_j$ shares
a cell with a vertex of $Q_j$.

\begin{lemma}[A comparison cover from an optimal CDS]\label{L-CoverFromOpt}
For each table $j$, $Y_j$ covers $R_j$ and
$Y_j\subseteq X_{B_j}(K_j^*)\cap(O\setminus O')$.
\end{lemma}
\begingroup
\begin{proof}
Each $r\in R_j$ is dominated by some vertex of $O$, which belongs
to $Y_j$ by definition. To prove the inclusion, take $x\in Y_j$ and choose
$r\in R_j\cap N[x]$. By \cref{L-BlockLocality}, $x\in B_j$.
If $x\in O'$, then $x\in Q_j\subseteq K_j^*$, contradicting
$r\notin N[K_j^*]$. Thus $x\in O\setminus O'$.
Since $x\in O\cap g(x)\cap N[W_j]$, \cref{it:core-table-representative}
gives a vertex of $Q_j$ in $g(x)$. This puts $x$ in
$X_{B_j}(K_j^*)$.
\end{proof}
\endgroup

\begin{lemma}[Cost of covering the remaining demands]\label{L-CoverCompare}
For each target core, \textup{\ConstructTable} computes a cover
$D_j^*=D_{B_j,\Omega_j}(K_j^*)$ with $c(D_j^*)\leq(1+\eta)c(Y_j)$.
A vertex of $W$ occurs in at most one $Y_j$, a vertex of $N(F)$ in
at most four, and a vertex of $F$ in none.
\end{lemma}
\begingroup
\begin{proof}
The core $K_j^*$ is enumerated and feasible by \cref{L-GroupCompare}.
By \cref{L-CoverFromOpt}, $Y_j$ is a cover using only its candidate
vertices. Thus the coverage test succeeds and \cref{L-CoreCover}
gives $c(D_j^*)\leq(1+\eta)c(Y_j)$.

If $x\in W$ belongs to $Y_j$, it equals or is adjacent to a demand
of $W_j$. By \cref{L-CallFamily}, only its own table is possible.
If $x\in N(F)$ belongs to $Y_j$, then it covers a demand in
$R_j\subseteq W_j$. By the counting argument preceding
\cref{L-ConnectionCompare}, this can happen for at most four tables.
Finally, no vertex of $F$ can cover a member of $W$.
\end{proof}
\endgroup

\paragraph{Total row cost.}
For each table take the row retained for $\pi_j(K_j^*)$.
It costs at most $c(K_j^*)+c(D_j^*)$ by \cref{L-RetainedRow}.
The following table bounds the coefficient of $c(x)$ for each $x\in O$.
Each $K_j^*$ is a subset of $O'$, and \cref{L-CoverFromOpt} gives
$Y_j\cap O'=\varnothing$ for every $j$. Thus only one middle column applies to $x$.
\begin{center}
\begin{tabular}{@{}lccc@{}}
\toprule
Location of $x$ & Cores if $x\in O'$ & Covers if $x\notin O'$ & Maximum\\
\midrule
$W$    & $1$    & $1+\eta$   & $1+\eta$\\
$N(F)$ & $4+10$ & $4(1+\eta)$ & $14$\\
$F$    & $0$    & $0$        & $0$\\
\bottomrule
\end{tabular}
\end{center}
The cover column counts $Y_j$ with the factor $1+\eta$.
The computed covers $D_j^*$ need not be subsets of $O$.
Since $0<\eta<1$, we obtain
\[
 J_F^*\leq\sum_j\bigl(c(K_j^*)+(1+\eta)c(Y_j)\bigr)
 \leq (1+\eta)c(O\cap W)+14c(O\cap N(F)).
\]
Using $c(O\cap W)\leq\OPT$ and $N(F)\subseteq N[F]$ gives the form
needed in \cref{sec:global}.

\begin{theorem}[A feasible choice of rows of bounded cost]\label{T-Compare}
Let $0<\eta<1$ and let $O$ be an optimal CDS. There is a feasible
choice of one row per table, and the minimum total row cost satisfies
\[
J_F^*\leq(1+\eta)\OPT+14c(O\cap N[F]).
\]
\end{theorem}
\begingroup
\begin{proof}
For every $j$, \cref{L-GroupCompare,L-CoverCompare} guarantee that a row
is kept for $\pi_j(K_j^*)$. The retained row may use a different
core, but it has the same partition. By \cref{T-Table,L-ConnectionCompare}
these rows give a feasible choice. Applying \cref{L-RetainedRow,L-CoverCompare}
to their costs gives
\[
 J_F^*\leq\sum_j c(K_j^*)+(1+\eta)\sum_j c(Y_j).
\]
By \cref{L-CallFamily,L-GroupCompare}, the core vertices in $W$
contribute exactly $c(O'_0)$. Those in $N(F)$ contribute at most
$14c(O'_1)$ by \cref{L-ConnectionCompare}. By
\cref{L-CoverFromOpt,L-CoverCompare}, only vertices of $O\setminus O'$
can contribute to the second sum. Hence
\begin{align*}
 J_F^*&\leq c(O'_0)+(1+\eta)c((O\setminus O')\cap W)\\
      &\quad{}+14c(O'_1)+4(1+\eta)c((O\setminus O')\cap N(F))\\
      &\leq (1+\eta)c(O\cap W)+14c(O\cap N(F)).
\end{align*}
Here $4(1+\eta)\leq14$, and the two contributions within each
of $W$ and $N(F)$ concern disjoint subsets of $O$. The result
follows from $c(O\cap W)\leq\OPT$ and $N(F)\subseteq N[F]$.
\end{proof}
\endgroup

\section{Dynamic Programming and Reconstruction}\label{sec:global}
\subsection{Preparing a Tree Decomposition for Row Selection}\label{sec:row-selection-decomposition}

By \cref{T-Compare}, a feasible choice of rows exists. To compute $J_F^*$,
we first construct a tree decomposition in which the anchors of each table
occur together in a bag. We then add a node for each table where the
dynamic program will choose its row.

\subsubsection{A Tree Decomposition of the Anchor Interaction Graph}\label{sec:table-lifting}

We start with the tables from \cref{alg:tables} and the decomposition
of $J=H/H_F$ from \cref{T-Force}.

\begin{definition}[Anchor interaction graph]\label{D-AnchorGraph}
The \emph{anchor interaction graph} $\Gamma$ has vertex set $A$.
Two vertices are adjacent in $\Gamma$ if and only if they belong to
the anchor set of the same table.
\end{definition}

For each table, its anchor set is therefore a clique in $\Gamma$ and is
contained in a bag of every tree decomposition of $\Gamma$.

Keep the tree of the given decomposition of $J$. In each bag, retain the
anchors. For each other vertex $x$ in the bag, use its grid position to
find all tables $T_{B,\Omega}$ with $x\in\Omega$. Replace $x$ by the
union of their anchor sets $A_{B,\Omega}$.

\begin{lemma}[A tree decomposition from the tables]\label{L-Lift}
If the given tree decomposition of $J$ has width $\tau$, the resulting
bags form a tree decomposition of $\Gamma$ with maximum bag size
$O(k^2(\tau+1))$.
\end{lemma}
\begin{proof}
Fix a table $T_{B,\Omega}$. As shown in the proof of \cref{L-LocalTime},
the cells whose interiors lie in $\Omega$ form a nonempty set connected
by shared sides. For each adjacent pair, the midpoint of the shared side
lies in $\Omega$ and is adjacent to both centers in $H$. Every other
grid vertex in $\Omega$ is adjacent to a cell center in $\Omega$.
All these vertices lie outside $H_F$, so they induce a nonempty
connected subgraph of $J$.

For any connected subgraph of $J$, the bags meeting it form a connected
subtree, since the subtrees of the endpoints of each edge intersect.
In particular this holds for the grid vertices in $\Omega$. For each
$a\in A_{B,\Omega}$, the contact with $P(F(a))$ gives an edge from
a cell center in $\Omega$ to $a$ in $J$ by
\cref{L-CellSetComponents} and the proof of \cref{T-Table}.
Thus the subtree for $\Omega$ intersects the original subtree of $a$.
After the replacement, the bags containing $a$ form the union of its
original subtree and the subtrees for all tables whose anchor sets
contain $a$. This union is connected.
A bag containing a center in $\Omega$ receives all of $A_{B,\Omega}$.
This covers every edge of $\Gamma$, and all anchors retain their
original occurrences.

In each coordinate the window intervals have length $k+40<2k$ in
cell units and their distinct starting positions are spaced at least
$k$ cells apart. A grid vertex lies in at most four window interiors
and in at most one free region per window. By \cref{T-Table}, each
nonanchor is replaced by at most $4\cdot24(k+40)^2$ anchors. Each
original bag has at most $\tau+1$ entries, giving the asserted bound.
\end{proof}

For the decomposition of $J$ from \cref{T-Force}, the maximum size of a
new bag is $b_*=O(k^3\delta^{-1}\log(kn))$.

We construct $\Gamma$ by listing the pairs of anchors in each table. To form
the new bags, we test which free regions contain each grid vertex outside $A$
in the original bags. There are at most $n$ windows, each with at most
$(k+40)^2$ regions since each region contains a different cell interior.
Since $H$ has size $O(k^2n)$, we can construct $\Gamma$ and its tree decomposition
in time polynomial in $k$, $n$, and the size of the given decomposition of $J$.
In round $i$, \cref{E-BR} constructs the decomposition of $H/K^{(i)}$ in
$(kn)^{O(1)}$ time. The further contraction to $J$ and the replacement of
bag entries above keep the same tree, so the decompositions of $J$ and
$\Gamma$ each have $(kn)^{O(1)}$ bags.

\subsubsection{Nice Decomposition and One Decision per Table}\label{sec:table-decisions}

Consider a finite family of connection tables and a tree decomposition of
their anchor interaction graph $\Gamma$ with maximum bag size $b$. We assume
that each vertex of $W$ is assigned to exactly one table and that the rows
satisfy the coverage and connectivity properties of \cref{T-Table}.

We assign the tables to nodes of the decomposition as follows.
\begin{enumerate}
\item Apply \cref{E-TDUpdate} to the given tree decomposition of $\Gamma$.
The resulting nice tree decomposition has empty root and leaf bags and
maximum bag size at most $b$. Every clique
is contained in some bag, so this also holds for the anchor set of each
table.
\item Choose an anchor $r\in A$ as the \emph{root anchor} and replace every bag $B_t$ by
$B_t\cup\{r\}$. The maximum size becomes at most $b+1$ and root and
leaf bags become $\{r\}$. Remove the introduce and forget nodes for $r$.
Each now has the same bag as its child. At this stage $r$ is simply
present in every bag and all table decisions are still to be made.
\item\label{step:assign-table} For each table, choose any node of the new decomposition whose bag
contains all the table's anchors. Immediately above the chosen node, insert
a \emph{decision node} with a copy of that bag and assign the table to the
new node.
\end{enumerate}
The dynamic program uses the bags and anchor sets. Introduce, forget, and
join nodes process partitions. At a decision node we choose one row of its
table, keeping the same bag.

\subsection{Computing the Minimum Total Row Cost}\label{sec:dp-transitions}

Fix a node $t$ with bag $B_t$ and a partition $p$ of $B_t$.
We consider all decision nodes in the subtree rooted at $t$ and seek a
minimum-cost choice of one row from each of their tables.
Start with a singleton block for every anchor
appearing in a bag of this subtree. Whenever a chosen row places two
anchors in the same block, merge their current blocks. Each block of the
resulting partition must intersect $B_t$. Restricting this partition to
$B_t$ must give $p$. If such choices exist, let $w_t(p)$ denote their
minimum total row cost.

At the root, $B_t=\{r\}$. Every block must then contain $r$, so a choice
giving the partition $\{\{r\}\}$ connects all anchors.

We compute these costs from the leaves to the root. At each internal
node $t$, we store $w_t(p)$ for each resulting partition $p$ and
pointers to the child partitions used to attain this cost.
When $t$ has one child, denote it by $t'$.

\paragraph*{Leaf node.} The bag contains only $r$, and there is no
table to process. Thus $w_t(\{\{r\}\})=0$.

\paragraph*{Introduce node.} Here $B_t=B_{t'}\cup\{v\}$ for an anchor $v\notin B_{t'}$. Since $v$
does not occur in the child subtree, no row chosen there can connect
$v$ to another anchor. We therefore add $\{v\}$ as a singleton block
to each child partition $q$, giving $w_t(q\cup\{\{v\}\})=w_{t'}(q)$.

\paragraph*{Forget node.} Here $B_t=B_{t'}\setminus\{v\}$. If $\{v\}$ is a block of a child partition
$q$, forgetting $v$ removes the last anchor of that block from the bag.
No later row can then connect the block to $r$, so we discard $q$.
Otherwise, we delete $v$ from its block but keep the remaining anchors
together to preserve connections through $v$. Denote the resulting
partition by $q|_{B_t}$.
Minimizing over the child partitions that give $p$, we obtain
\[
  w_t(p)=\min\bigl\{w_{t'}(q)\mid q|_{B_t}=p,\ \{v\}\notin q\bigr\}.
\]

\paragraph*{Join node.} Let $t_1$ and $t_2$ be the children of $t$, so $B_t=B_{t_1}=B_{t_2}$.
A connection may use rows from both subtrees. Since every anchor
shared by the two subtrees lies in $B_t$, we combine their connections
by taking the join $q_1\sqcup q_2$ of the two child partitions.
The two subtrees process disjoint sets of tables, so
\[
  w_t(p)=\min_{q_1\sqcup q_2=p}
          \bigl(w_{t_1}(q_1)+w_{t_2}(q_2)\bigr).
\]

\paragraph*{Decision node.} Here $B_t=B_{t'}$.
For each child partition $q$, we try every row of the table
assigned to $t$. For the $i$th row, extend
$\pi_i$ to $B_t$ by adding a singleton block for each anchor of $B_t$
outside the table's anchor set.
The resulting partition is $q\sqcup\pi_i$.
Thus
\[
  w_t(p)=\min_{\substack{q,i\\q\sqcup\pi_i=p}}
          \bigl(w_{t'}(q)+c(S_i)\bigr).
\]
For each resulting $p$, also store the row number used to attain $w_t(p)$.

At the root $t$, report infeasibility if no cost is recorded for
$\{\{r\}\}$. Otherwise return $w_t(\{\{r\}\})$ and follow the pointers
to recover one row from each table.

\begin{lemma}[Correctness of the dynamic program]\label{L-ExactDP}
If a feasible choice exists, the dynamic program computes the minimum
total row cost $J_F^*$ and recovers a choice attaining it. Otherwise,
it reports infeasibility.
\end{lemma}
\begin{proof}
We prove by induction from the leaves that for each partition $p$ of
$B_t$ the algorithm records $w_t(p)$ if it is defined and no cost
otherwise.

Restrict any choice satisfying the conditions for $p$ to a child
subtree. Every resulting block must intersect the child bag. Indeed,
if a block missed that bag, its anchors could occur only in that
subtree, since the bags containing each anchor form a connected
subtree. By step~\ref{step:assign-table} of \cref{sec:table-decisions},
no table outside the child subtree could merge this block with
another. The block would then be disjoint from $B_t$, a contradiction.

At a leaf, the empty choice gives the only partition $\{\{r\}\}$ at
cost zero.

At an introduce node, $v\in B_t\setminus B_{t'}$ cannot occur in the
child subtree by connectedness. Thus $v$ forms a singleton block.
Since no table is processed at $t$, the only change is to extend
$q$ to $q\cup\{\{v\}\}$ at no extra cost.

At a forget node, the partition on all anchors in the subtree stays
the same. A block is disjoint from $B_t$ exactly when its intersection
with $B_{t'}$ is $\{v\}$. Thus we must exclude precisely the child
partitions $q$ with $\{v\}\in q$. Each remaining $q$ gives $q|_{B_t}$
without changing the cost.

At a join node, the two subtrees process disjoint sets of tables, so
any two child choices can be combined and their costs add. By
connectedness, the subtrees share exactly the anchors of $B_t$.
A connection can therefore pass from one side to the other only at
these anchors. Hence the combined choice induces $q_1\sqcup q_2$ on
$B_t$, and every block still intersects $B_t$.

At a decision node, each choice consists of a child choice and one
row of the assigned table. Any row can be added since it only merges
blocks and $B_t=B_{t'}$. All anchors of the table lie in $B_t$, so
row $i$ gives exactly $q\sqcup\pi_i$ on the bag and adds $c(S_i)$
to the cost.

Every choice at $t$ is thus covered by a recurrence. In each case,
replacing a child choice by one of minimum cost for the same partition
preserves the parent partition. By induction, the minimum computed
for each $p$ is therefore $w_t(p)$.

At the root, every block must contain $r$, so the choices are exactly
the feasible ones. The root records $J_F^*$ if a feasible choice
exists and no cost otherwise. Following the pointers and reading the
row number at each decision node recovers a minimum-cost choice.
\end{proof}

\subsection{Representative Families and Reconstruction}

The number of partitions of a bag $B_t$ is
$\Bell(|B_t|)=2^{\Theta(|B_t|\log |B_t|)}$.
To reduce the number of weighted partitions stored at each node, we
apply \cref{E-RP} to the family $\mathcal A$ obtained from the recurrence
in \cref{sec:dp-transitions}. For every partition $\sigma$ of $B_t$,
the resulting representative subfamily preserves
$\operatorname{opt}(\sigma,\mathcal A)$, the minimum weight $w$ among
all $(p,w)\in\mathcal A$ for which $p\sqcup\sigma$ has one block.
We follow the pointers from the root to recover the chosen rows.

\begin{theorem}[Row selection with representative families]\label{T-DP}
The dynamic program of \cref{sec:dp-transitions} can compute the minimum total
row cost $J_F^*$ while retaining a representative subfamily of at most
$2^{|B_t|}$ weighted partitions at each node $t$.
Furthermore, the algorithm can recover the choice of rows.
\end{theorem}
\begin{proof}
Multiply every vertex cost by the product of the positive denominators
of all vertex costs. The row costs and their sums are now nonnegative
integers. This common positive factor preserves all minimizing choices.

We prove by induction that the retained family at each node represents
the full family of weighted partitions in \cref{sec:dp-transitions}.
This is immediate at a leaf. Introducing an anchor inserts a singleton,
and forgetting an anchor is precisely the legal projection in
\cref{E-RP}. At a join node we take the join of the two child families.

At a decision node, fix the $i$th row. In each block of $\pi_i$, choose
one anchor and glue it to every other anchor in that block. This turns
each child partition $q$ into $q\sqcup\pi_i$. Shift all weights by the
cost of the row and take the union of the resulting families over all rows.

By \cref{E-RP}, all these operations preserve representation. Keeping
only the minimum weight for each $p$ also preserves
$\operatorname{opt}(\sigma,\mathcal A)$ for every $\sigma$, since
$|p\sqcup\sigma|$ is independent of the weight. The reduction in
\cref{E-RP} preserves these values and leaves at most $2^{|B_t|}$
weighted partitions.

At the root, the only partition of the bag is $\sigma=\{\{r\}\}$.
By \cref{L-ExactDP}, dividing $\operatorname{opt}(\sigma,\mathcal A)$
by the scaling factor gives $J_F^*$. Since the reduction selects a
subfamily, each retained entry keeps its own child pointers and, at a
decision node, its row number. Backtracking recovers a choice attaining
the minimum whenever one exists.
\end{proof}

By \cref{L-Recover}, the union $S_F$ of $F$ and the vertex sets of
the chosen rows is a CDS of cost at most $c(F)+J_F^*$.

\subsection{Running Time for a Fixed Forced Set}\label{sec:final-solution}

\Cref{alg:global} summarizes row selection and reconstruction for a fixed forced set $F$.

\begin{algorithm}[htbp]
\caption{Global optimization and reconstruction}\label{alg:global}
\begin{algorithmic}[1]
\Require $\mathcal I$, $F$, the anchors $A$ and their components $F(a)$, the tables, $J$, and a tree decomposition of $J$.
\Ensure A CDS $S$ for this branch, or \emph{infeasible}.
\State Construct $\Gamma$ on $A$. Two vertices are adjacent in $\Gamma$ if and only if they belong to the anchor set of the same table.\label{line:global-graph}
\State In each bag, retain its anchors and replace each other vertex $x$ by $\bigcup_{(B,\Omega):\,x\in\Omega} A_{B,\Omega}$.\label{line:tab-bags}
\State Convert the resulting tree decomposition of $\Gamma$ into a nice decomposition.
\State Add a root anchor $r$ to every bag and remove the introduce and forget nodes for $r$.
\State For each table, choose a node whose bag contains all the table's anchors. Copy that bag to a new decision node just above the chosen node and assign the table to the new node.
\State Run the partition DP, reducing families after valid operations.
\If{no partition is recorded at the root}
  \State \Return infeasible.
\EndIf
\State Follow the backpointers to recover the chosen row in each table.
\State \Return the union of $F$ and the vertex sets of the chosen rows.
\end{algorithmic}
\end{algorithm}

\begin{lemma}[Global optimization and recovery time]\label{L-GlobalTime}
Given the tables and a tree decomposition of $\Gamma$ with $(kn)^{O(1)}$
bags of size at most $b$, row selection, reconstruction, and verification
take $2^{O(b+k^2\log k)}\,n^{O(1)}$ time.
\end{lemma}
\begin{proof}
By \cref{E-TDUpdate}, converting the given decomposition to a nice
one takes $(kn)^{O(1)}$ time, since each bag contains at most $n$
anchors. Adding $r$, finding a containing bag for each of the at most
$n(k+40)^2$ tables and inserting the decision nodes also take
$(kn)^{O(1)}$ time.

After adding $r$, each bag has size at most $s=b+1$.
By \cref{T-DP}, each child contributes at most $2^s$
weighted partitions. A decision node for a table with $q$ rows tries
at most $q2^s$ pairs. Each pair requires at most $s$ gluing operations
and one cost addition. A join node tries at most $2^{2s}$ pairs.
The other nodes process at most one child family. By \cref{E-RP},
reduction takes $2^{O(s)}$ time per input entry.

Each table is processed at exactly one decision node.
By \cref{L-LocalTime}, the total number of rows processed over all
decision nodes is at most
\[
 n(k+40)^2\Bell\bigl(24(k+40)^2\bigr)
 \leq n\,2^{O(k^2\log k)},
\]
since $\Bell(q)\leq q^q$ for $q\geq1$. Reading a row, including its
vertex set, takes $(kn)^{O(1)}$ time.

Summing over the nodes gives $2^{O(b+k^2\log k)}n^{O(1)}$ time.
The backtracking of \cref{L-ExactDP} visits each decision once.
Forming the union in \cref{L-Recover} and checking domination and
connectivity in $G$ also fit this bound.
\end{proof}

\begin{theorem}[Solving a branch]\label{T-Solve}
Fix a nonempty forced set $F$ in a prepared \textup{\textsc{MWCDS}} instance and let
$0<\eta<1$. Suppose the block partition satisfies
block isolation and we are given the graph $H$ of \Cref{D-Grid} and a
width-$\tau$ tree decomposition of $J=H/H_F$ with $(kn)^{O(1)}$ bags.
We can compute a CDS $S_F$
such that, for every fixed optimal CDS $O$,
\[
c(S_F)\leq c(F)+J_F^*
\leq(1+\eta)\OPT+c(F)+14c(O\cap N[F]).
\]
The total running time is
\[
  n^{O(k^2+\eta^{-9})}
  +2^{O(k^2(\tau+\log k))}\,n^{O(1)}.
\]
\end{theorem}
\begin{proof}
By \cref{T-Compare}, a feasible choice of rows exists and
\[
 J_F^*\leq(1+\eta)\OPT+14c(O\cap N[F]).
\]
By \cref{L-ExactDP,T-DP}, we can recover a choice of rows of total
cost $J_F^*$. By \cref{L-Recover}, the union of their vertex sets
with $F$ gives a CDS $S_F$ of cost at most $c(F)+J_F^*$.

By \cref{L-LocalTime}, constructing the tables takes
$n^{O(k^2+\eta^{-9})}$ time. The decomposition of $J$ has
$(kn)^{O(1)}$ bags, each with at most $|V(H)|=O(k^2n)$ entries.
The construction in \cref{sec:table-lifting} takes $(kn)^{O(1)}$
time and preserves the number of bags. By \cref{L-Lift}, the resulting
tree decomposition of $\Gamma$ has maximum bag size $b=O(k^2(\tau+1))$.
Substituting this value in \cref{L-GlobalTime} bounds the remaining
time by $2^{O(k^2(\tau+\log k))}n^{O(1)}$. Adding the two bounds
proves the result.
\end{proof}

\paragraph{Choosing the final solution.}
Check each branch output for domination and connectivity in the original
graph $G$. Among all feasible outputs, return a set $S$ of minimum cost
$c(S)$. {Fix an optimal CDS $O$ and take the branch guaranteed
by \cref{T-Force}. If its forced set is empty, \cref{sec:window-tables}
gives a CDS of cost at most $(1+\eta)\OPT$. Otherwise \cref{T-Solve}
bounds its cost by $(1+\eta)\OPT+c(F)+14c(O\cap N[F])$. The set $S$
costs no more than the output of this branch.}
{Combining the resulting bound with}
$c(C)\leq5\OPT$ and $M=11664$, we obtain
\[
c(S)\leq(1+\eta+5\gamma_F+14\gamma_N)\OPT
=\left(1+\eta+\frac{1744}{k}+664848\delta\right)\OPT.
\]
By \eqref{eq:accuracy-parameters}, each of the last two terms in
parentheses is at most $e/4$. Thus $c(S)\leq(1+3e/4)\OPT\leq(1+\varepsilon)\OPT$.

{If $F=\varnothing$, the procedure in \cref{sec:window-tables}
takes at most the time needed to construct a single table.}
With the parameters in \eqref{eq:accuracy-parameters}, there are
$k^2t=O(\varepsilon^{-3}\log(n/\varepsilon))$ branches.
For each table, we enumerate $n^{O(\varepsilon^{-2})}$ cores and make
at most one covering call per core
(\cref{sec:enumerating-cores,sec:covering-table-demands}).
By \cref{L-LocalTime}, building the tables takes $n^{O(\varepsilon^{-9})}$
time per branch. Substituting the width bound of \cref{T-Force} into
\cref{T-Solve} bounds the remaining time per branch by
$(n/\varepsilon)^{O(\varepsilon^{-4})}$. For $n\geq2$, the bound
$\varepsilon^{-4}\log(1/\varepsilon)=O(\varepsilon^{-9})$ gives a
total running time of $n^{O(\varepsilon^{-9})}$.

\section{Conclusion}\label{sec:conclusion}
We establish a deterministic PTAS for \textsc{MWCDS} on UDGs with
rational coordinates and nonnegative rational vertex costs,
resolving an open question posed by \citet{Ambuhl2006}.

For future work, a natural question is whether \textsc{MWCDS} admits a PTAS on
disk graphs with arbitrary disk radii.
Meanwhile, \citet{KisfaludiBakMarx2026} obtained PTASs on UDGs for the unweighted
versions of \textsc{Steiner Tree} and the \textsc{Subset Traveling Salesman Problem};
it remains open whether either problem still admits a PTAS for arbitrary terminal sets
and nonnegative vertex costs.

\section*{Declaration of generative AI use}
OpenAI's ChatGPT (GPT-6 Pro) was used for research exploration, proof checking, and manuscript
preparation. The authors independently verified the results, reorganized the paper's structure,
rewrote the manuscript, and take full responsibility for its content.

\end{document}